\documentclass[preprint,a4paper,12pt]{elsarticle}
\usepackage{eso-pic}
\usepackage{graphicx}
\usepackage{subcaption}
\usepackage{booktabs}
\usepackage{braket}
\usepackage{mathtools}
\usepackage{lmodern}
\usepackage[a4paper,margin=2.2cm]{geometry}
\usepackage{amsmath,amssymb}
\usepackage{array}
\usepackage{enumitem}
\usepackage{listings}
\usepackage{xcolor}
\usepackage{tikz}
\usetikzlibrary{arrows.meta,positioning,shapes.geometric,fit,backgrounds}
\usepackage{xurl}
\usepackage{forest}
\usepackage{float}
\usepackage{hyperref}
\usepackage[ruled,vlined]{algorithm2e}
\DontPrintSemicolon
\SetKwComment{Comment}{\(\triangleright\) }{}
\hypersetup{colorlinks=true,linkcolor=blue,urlcolor=blue,citecolor=blue}

\newcommand{\code}[1]{\texttt{#1}}

\newcommand{\preprintnumber}[1]{%
  \AddToShipoutPictureBG*{%
    \AtPageUpperLeft{%
      \hspace{0.96\paperwidth}%
      \raisebox{-1.5cm}[0pt][0pt]{%
        \makebox[0pt][r]{\texttt{#1}}%
      }%
    }%
  }%
}

\definecolor{codekeyword}{RGB}{176,0,64}
\definecolor{codeoperator}{RGB}{102,102,102}
\definecolor{codecomment}{RGB}{61,122,122}
\definecolor{codestring}{RGB}{186,33,33}
\lstdefinestyle{ocode}{%
  language=C,
  basicstyle=\small\ttfamily,
  keywordstyle=\color{codekeyword},
  commentstyle=\itshape\color{codecomment},
  stringstyle=\color{codestring},
  literate={*}{{\color{codeoperator}*}}1
           {&}{{\color{codeoperator}\&}}1,
  breaklines=true,
  tabsize=2,
  columns=fullflexible,
  keepspaces=true
}
\begin{document}
\preprintnumber{DESY-26-182}

\title{Porting openQCD to GPU architectures}

\begin{frontmatter}

  \author{Antonio Rago}
  \ead{rago@qtc.sdu.dk}

  \affiliation{organization={$\hbar$QTC \& IMADA, University of Southern Denmark}, addressline={Campusvej 55}, city={5230 Odense}, country={Denmark}}

  \author{Stefan Schaefer}
  \ead{stefan.schaefer@desy.de}
  \affiliation{organization={John von Neumann-Institut f\"ur Computing NIC, Deutsches Elektronen-Synchrotron DESY}, addressline={Platanenallee 6}, city={15738 Zeuthen}, country={Germany}}

  \begin{abstract}
  The openQCD code is widely used for simulating quantum chromodynamics on a lattice
  using improved Wilson fermions. We describe a GPU code which replicates its solver
  functionality, with a focus on the design choices involved in the port, including a
  structure-of-arrays memory layout and a centralized CUDA-aware MPI communication
  layer. The GPU implementation is validated against the CPU reference through direct
  field-level comparison of the kernels and solver components, organized in a layered
  suite of check programs that runs in continuous integration. Its performance is assessed
  on current GPU systems: on the JUPITER Booster, the deflated SAP--GCR solver solves
  the Dirac equation on a $192\times 64^3$ lattice in 8.66~s on 8 GH200 GPUs, with a
  strong-scaling efficiency of 81.9\% at 16 GPUs, and the principal solver kernels
  sustain substantial fractions of the available memory bandwidth. At the current stage,
  the port is limited to the solvers of the Dirac equation; porting the gauge and
  fermion forces required for the generation of gauge fields is left as the next step.
  \end{abstract}
\end{frontmatter}
    \section{Introduction}
The simulation of quantum chromodynamics using a discretisation on a four-dimensional Euclidean lattice 
has a long tradition of efficient use of high performance computing resources. The discrete path
integral is evaluated using a Markov Chain Monte Carlo, where an ensemble of gauge field configurations
is generated on which the observables in question are evaluated. Traditionally, the generation of these
lattices is the computationally most demanding part of the full computation. In recent
years, however, challenging observables requiring many solutions of the Dirac equations have been targeted, for which this is
no longer the case.

A number of codes to perform these simulations have been developed over the years. Among those under active use
are Chroma\cite{Edwards:2004sx}, Grid\cite{Boyle:2015tjk}, HiRep\cite{Drach:2025eyg}, MILC\cite{milc}, tmLQCD\cite{Jansen:2009xp}, QUDA\cite{Clark:2009wm} as well as openQCD, which is the subject of this paper.
The package \cite{Luscher:2012av,openQCD} is focused on the simulation of improved Wilson fermions~\cite{Wilson:1974sk,Sheikholeslami:1985ij}. Notable innovations have
been the deflated solver for the Dirac equation\cite{Luscher:2007se}, open boundary conditions in time addressing the problem of topological
freezing\cite{Luscher:2011kk} as well as twisted mass reweighting\cite{Luscher:2008tw} mitigating the issues that exceptional configurations indicate for the simulation.
 In recent years a stabilised version of improved Wilson fermions
has been introduced along with support for quadruple precision numbers and the SMD algorithm, aimed at addressing the challenges
posed by master field simulations\cite{Francis:2019muy}.

Here we describe an effort to port the openQCD code to GPUs.
The original code has been developed with the typical CPU based high performance computing hardware of the last decades in mind, including also
SSE and AVX inline assembly, with the recent addition of the OpenMP framework for multi-threading.
Many choices in the development of the code, such as the memory layout and the way to navigate the four-dimensional lattice, are efficient
on CPU based architectures, but pose challenges in porting the code.

\subsection{Challenges}
Porting openQCD to GPU architectures requires substantially more extensive modifications to the code than the
earlier ports to new CPU hardware, such as the AVX extensions or the
Power chips of the BlueGene series. In these cases, the basic structure of the code could remain, but some
inline assembly had been inserted to make use of the SIMD capabilities.

In the present case, many more aspects of the code have to be changed, such 
that for the low-level routines it amounts to a re-implementation 
using CUDA instead of plain C.
Nevertheless, it is still a port of the original code in the sense that 
the high level interface remains the same. Also the basic routines are 
checked against their CPU counterparts. At present, all algorithms remain
the same. The validation checks compare the GPU kernels and preconditioner
components with their CPU counterparts to precision-level tolerances, and
both implementations reach the same solver convergence status on all
tested configurations; agreement of the full-solver solutions themselves
is implied by this component-level agreement rather than measured directly.
In the development of the GPU version, this equivalence of the two codes is used
in a continuous integration pipeline.

The main challenges in this project have been the heavy reliance of the CPU code
on lookup tables for the navigation of the lattice and the implementation
of the block structures used in the Dirac solver algorithms~\cite{Luscher:2003qa,Luscher:2007se}, the memory layout itself as well as MPI communication
which frequently was not as much hidden behind the computation as it could be.
As also true in other cases, the latter had been completely sufficient 
in the case of the CPU based clusters for which the code had been developed.
Since the balance between the computational capabilities and the speed 
of communications is quite different on the two architectures, we needed to 
re-work some of these strategies.

\subsection{Guiding principles}
Porting a code to a new architecture requires balancing the scope of the changes,
and hence the risk of introducing errors, against the potential performance benefit
of optimising the routines that dominate execution time on the target architecture.
Because the relative cost of routines can differ substantially across architectures,
this prioritisation must be guided by measurements on the target system.

We measure the performance of the code on a few CLS configurations of the J250 ensemble, which  
has a lattice spacing of roughly $0.064~\mathrm{fm}$ and pion mass $m_\pi\approx 200~\mathrm{MeV}$\cite{Bruno:2014jqa,Bruno:2016plf,BaryonScattering:2026nqj} with
volume $V/a^4=192\times 64^3$.

For comparison, we perform a test run on the PAX cluster at DESY in Zeuthen, which consists of 
nodes with one AMD EPYC 9754 128-core processor each. 
Using 8 nodes, the deflated solver takes $24.9~\mathrm{s}$ for one inversion.
For the evaluation of the GPU code, runs on the JUPITER Booster at FZ J\"ulich, which uses NVIDIA GH200 GPUs,
as well as on Leonardo at CINECA, which uses NVIDIA A100 GPUs, have been performed.

\section{Solver algorithm}
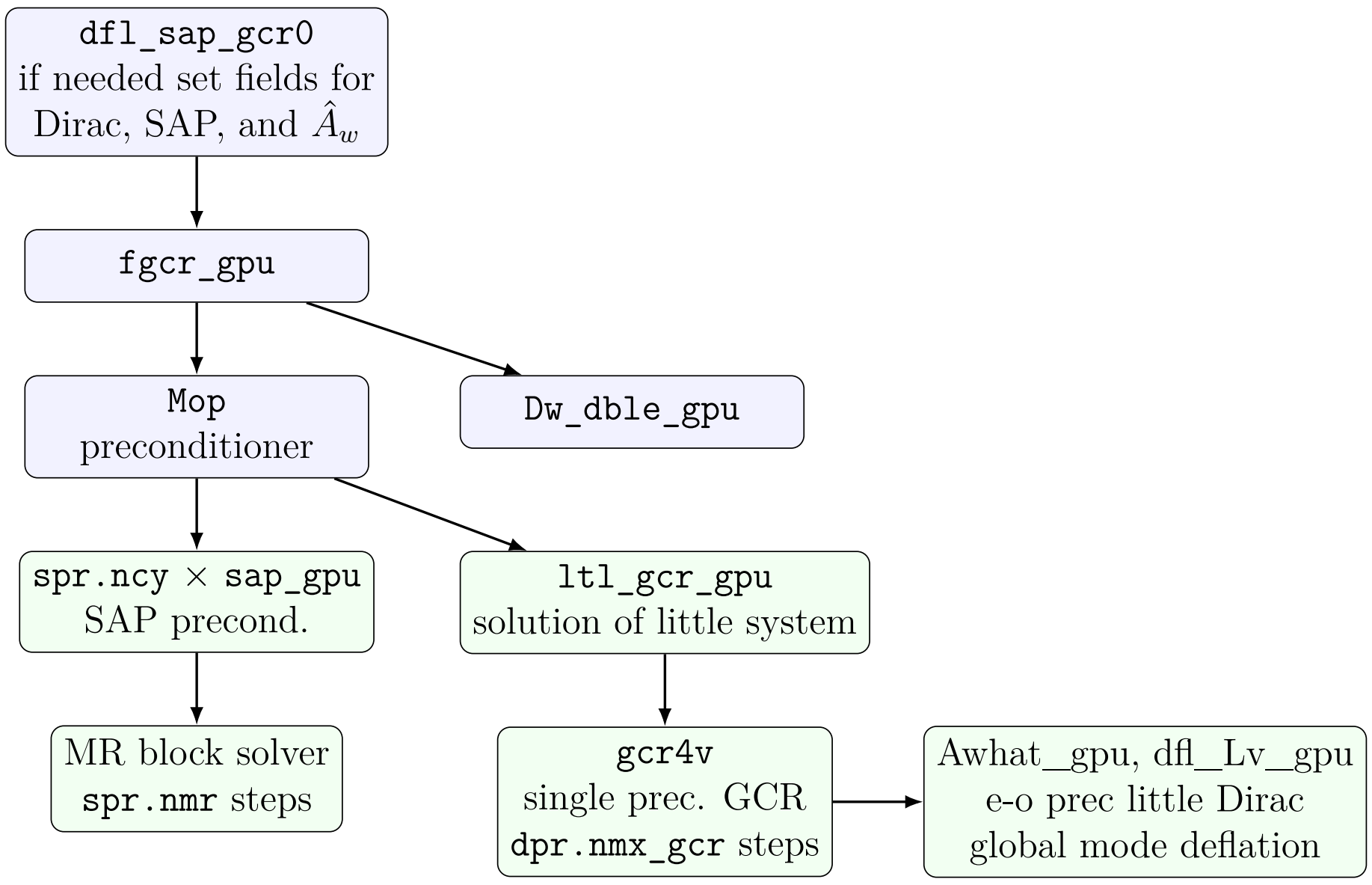
\begin{figure}[t]
\centering
\newcommand{\dflsapgcrscale}{0.8}
\scalebox{\dflsapgcrscale}{%
\begin{tikzpicture}[
  node distance=8mm and 10mm,
  box/.style={draw, rounded corners, align=center, minimum width=3.8cm, minimum height=8mm, fill=blue!5},
  smallbox/.style={draw, rounded corners, align=center, minimum width=3.2cm, minimum height=7mm, fill=green!5},
  arrow/.style={-{Latex[length=2mm]}, thick}
]

\node[box] (main) {\texttt{dfl\_sap\_gcr0}\\ if needed set fields for\\ Dirac, SAP, and $\hat A_w$};
\node[box, below=of main] (fgcr) {\texttt{fgcr\_gpu}};
\node[box, below right=of fgcr] (dop) {\texttt{Dw\_dble\_gpu}};
\node[box, below =of fgcr] (mop) {\texttt{Mop}\\preconditioner};
\node[smallbox, below right=of mop] (ltl) {\texttt{ltl\_gcr\_gpu}\\
solution of little system};
\node[smallbox, below=of mop] (sap) {\texttt{spr.ncy} $\times$ \texttt{sap\_gpu}\\SAP precond.};
\node[smallbox, below=of sap] (mr) {MR block solver\\ \texttt{spr.nmr} steps};
\node[smallbox, below=of ltl] (prec) {\texttt{gcr4v}\\ single prec. GCR\\ \texttt{dpr.nmx\_gcr} steps};
\node[smallbox, right=of prec] (awhatp) {Awhat\_gpu, dfl\_Lv\_gpu\\e-o prec little Dirac\\ global mode deflation };

\draw[arrow] (main) -- (fgcr);
\draw[arrow] (fgcr) -- (dop);
\draw[arrow] (fgcr) -- (mop);
\draw[arrow] (mop) -- (ltl);
\draw[arrow] (mop) -- (sap);
\draw[arrow] (sap) -- (mr);
\draw[arrow] (ltl) -- (prec);
\draw[arrow] (prec) -- (awhatp);

\end{tikzpicture}}
\caption{High-level call structure of the GPU deflated SAP+GCR solver.\label{f:dflsapgcr}}
\end{figure}

Despite decades of improvements, the solution of the Dirac equation is still the most 
time-consuming part of most lattice QCD simulations and we therefore port the solvers implemented in openQCD as a
first step. The CPU code offers a variety of Krylov-subspace solver algorithms. At small quark masses,
the most efficient choice is the deflated SAP--GCR\cite{Luscher:2007se}
(\code{DFL\_SAP\_GCR}). It is a GCR algorithm preconditioned by the Schwarz
alternating procedure\cite{Luscher:2003qa}, with a deflation subspace based
on local coherence. We therefore focus on this solver. The \code{SAP\_GCR} employs the same
general strategy without the deflation. The (multi-shift) conjugate gradient algorithms are rather straightforwardly 
ported, because they only need the Dirac operator and linear algebra. For the latter, we use the cuBLAS library provided by current 
CUDA implementations~\cite{cublasguide,progguide}. We give an overview of the call structure of the deflated
solver in Fig.~\ref{f:dflsapgcr} and explain it in the rest of this section.
Algorithms~\ref{alg:sap}--\ref{alg:mop} summarise the components of the
solver, together with the routines of Fig.~\ref{f:dflsapgcr} that implement
them.

\begin{algorithm}[b]
\caption{One SAP cycle (the \code{sap\_gpu} and MR boxes in Fig.~\ref{f:dflsapgcr}).\label{alg:sap}}
\KwIn{correction $\delta$ (initially zero) and residual $r$ on the SAP block grid}
\KwOut{updated $\delta$ and $r$}
\For{$p\in\{\text{even},\text{odd}\}$}{
  \ForEach{block $B$ of parity $p$ \Comment{in parallel, one kernel launch}}{
    solve $D_B\,x_B\approx r_B$ by $n_\mathrm{mr}$ MR iterations, from $x_B=0$\;
    $\delta\leftarrow\delta+x_B$ \Comment{$x_B$ is zero outside $B$}\;
  }
  update $r$ on the blocks of parity $p$ and their boundary shells \Comment{local exchange}\;
}
\end{algorithm}
\subsection{SAP solver}
The SAP iteration consists of solves of the Dirac equation confined to small blocks, 
where Dirichlet boundary conditions are imposed on the Dirac operator~\cite{Luscher:2003qa}.
This strategy maps naturally to the GPU architecture. Typically, quite small blocks
are used here, e.g. $4^4$ sites, such that a 
large fraction of the system can be loaded into shared memory. The lattice is divided into two
sets of such blocks in a checkerboard manner. A given residual of the Dirac equation can now
 be improved by approximately solving the Dirac equation restricted to one of these sets.
The algorithm consists of $n_\mathrm{cy}$ applications of the \code{sap\_gpu} routine.
In each of those a 
very simple local Krylov solver is run for a fixed number of iterations, followed by an update
of the residual, for each of the two parities of the SAP blocks.
The SAP is not employed as a solver itself but as a preconditioner to the outer GCR.
Note that this preconditioner does not require any global reductions, which is also an advantage on GPU systems.
Algorithm~\ref{alg:sap} shows one such cycle, where $r_B$ denotes the
restriction of the residual $r$ to the block $B$ and block fields are
extended by zero outside their block.

\subsection{Local deflation}
By construction, the SAP preconditioner is most efficient on ultraviolet modes of the 
Dirac equation. In particular at small quark masses a specialised method for the long range
part is essential to prevent the time-to-solution from increasing with decreasing quark
mass. To this end, the empirical property of local coherence can be exploited~\cite{Luscher:2007se}. 
The essential object here is the Dirac operator projected into a space spanned by
block vectors. The latter are generated by inverse iteration: approximate inverses of
the block-local Dirac operator (the SAP preconditioner) are applied to random source
fields, and the smoothed fields so obtained are projected onto the block basis; further
steps apply deflated smoothing, using the subspace generated so far, before the SAP
is applied again. This construction is motivated by local
coherence, i.e.\ the empirical property that the low modes of the Dirac operator,
restricted to a block, are approximately linear combinations of a small set of
local fields. Algorithm~\ref{alg:gen} summarises the construction.

\begin{algorithm}[t]
\caption{Generation of the deflation subspace (\code{dfl\_modes}; it precedes the solve and is therefore not part of Fig.~\ref{f:dflsapgcr}).\label{alg:gen}}
\KwIn{$N_s$ random fields $\psi_1,\ldots,\psi_{N_s}$}
\KwOut{block vectors $\{\psi_{n,i}\}$ and the associated operator $A_w$}
smooth the $\psi_i$ by SAP cycles\;
project the $\psi_i$ onto the block basis and orthonormalise them block by block\;
\For{$k=1,\ldots,n_\mathrm{inv}$}{
  construct the $A_w$ from the current block vectors\;
  smooth the $\psi_i$ through little-system solves (Alg.~\ref{alg:ltl}) \Comment{deflated smoothing}\;
  renormalise and re-orthonormalise the block vectors\;
}
\end{algorithm}

With $N_s$ global modes and a block size of $N_{b,1}N_{b,2}N_{b,3}N_{b,4}$, we
then have $N_s\,V_\mathrm{dfl}$ block vectors in total, where
$V_\mathrm{dfl}=(V/a^4)/(N_{b,1}N_{b,2}N_{b,3}N_{b,4})$ is the number of blocks. Due to the 
nearest-neighbour structure of the Wilson-Dirac operator, the so-called little Dirac operator $A_w$
has, for each of the $V_\mathrm{dfl}$
blocks, an $N_s\times N_s$ matrix on the block diagonal as well as, for each of the
eight lattice directions, a corresponding matrix coupling to the neighbouring block,
\begin{equation}
A_{n,m}(i,j)=(\psi_{n,i},D \psi_{m,j})
\end{equation} 
where $\psi_{n,i}$ is the $i$th vector on the $n$th block.
The associated linear equation can be solved using even-odd preconditioning in the same way as it is done for the original Dirac operator.
Also, the $N_s$ global modes can be deflated easily from the system.

The smoother is constructed by projecting the current residual to the deflation subspace, spanned by all the
block vectors. Using the solution of the little Dirac equation in the full space, the improved solution is obtained.
Explicitly, the right-hand side $v$ is the projection of the residual onto the block vectors, $u$ denoting the solution of the little system, which
is then lifted back to the full space
\begin{equation}
v_{n,i}=(\psi_{n,i},\rho)\,,\qquad
 A_w\,u=v\,,\qquad
\phi_\mathrm{dfl}=\sum_{n,i}u_{n,i}\,\psi_{n,i}\,.
\label{eq:projlift}
\end{equation}

The solver algorithm for the symmetrically even-odd preconditioned little system is again a GCR, which is run
in double precision, typically to a normalised residual (the residual norm relative
to the norm of the source) of order $10^{-2}$. For this, the even-odd preconditioned little
operator $\hat A_w$ is defined by 
\begin{equation}
(\hat A_w)_{n,m} =\delta_{n, m}-\sum_k A_{n,n}^{-1} A_{n,k}A^{-1}_{k,k}A_{k,m}\,,
\end{equation}
where $n$ and $m$ label even blocks, while the sum over the blocks $k$ runs over
their odd neighbours, of which there are at most eight. This form has the 
advantage that one needs only functions which apply $A_{n,n}^{-1} A_{n,k}$ going from even to odd blocks 
and vice versa.
It is preconditioned in two ways: by a single-precision GCR and by deflating the
so-called little-little system, the restriction of the even-odd preconditioned
little operator to the span of the $N_s$ global modes from which the block modes
have been constructed. These projections
require scalar products, whose global reductions are a relatively costly operation in a multi-GPU setting.
Algorithm~\ref{alg:ltl} summarises this solve.

\begin{algorithm}[t]
\caption{Little-system solve (the \code{ltl\_gcr\_gpu} box of Fig.~\ref{f:dflsapgcr}).\label{alg:ltl}}
\KwIn{right-hand side $v$ of the little system, typical tolerance $\sim10^{-2}$}
\KwOut{$u$ with $A_w\,u\approx v$}
apply a restarted flexible GCR (the same method as the outer solver) to $A_w\,u=v$, with\;
\quad operator $\hat A_w$, deflated by the $N_s$ global modes
(the \code{Awhat\_gpu} and \code{dfl\_Lv\_gpu} boxes of Fig.~\ref{f:dflsapgcr}), double precision\;
\quad preconditioner: a single-precision GCR (the \code{gcr4v} box of
Fig.~\ref{f:dflsapgcr}), applied to the deflated system\;
\end{algorithm}

The two preconditioners are combined into the final preconditioner $M$ applied by the outer
solver. Given a residual $\rho$, the deflation correction
$\phi_\mathrm{dfl}=D_\mathrm{dfl}^{-1}\rho$ is computed by projecting $\rho$ onto the
deflation subspace, solving the little system, and lifting the solution back to the
full space. The correction is subtracted from $\rho$ through $D\,\phi_\mathrm{dfl}$,
the remaining residual is smoothed by the $n_\mathrm{cy}$ SAP cycles,
and the two corrections are added,
\begin{equation}
M\rho \;=\; \phi_\mathrm{dfl} + M_\mathrm{SAP}\,(\rho - D\,\phi_\mathrm{dfl})\,,
\end{equation}
where $M_\mathrm{SAP}$ denotes the SAP smoother and $D$ the Wilson-Dirac operator.
Algorithm~\ref{alg:mop} lists the steps.

\begin{algorithm}[t]
\caption{The combined preconditioner $M$ (the \code{Mop} box of Fig.~\ref{f:dflsapgcr}).\label{alg:mop}}
\KwIn{residual $\rho$}
\KwOut{correction $\phi=M\rho$ and $D\phi$}
$v_{n,i}\leftarrow(\psi_{n,i},\rho)$ \Comment{projection, \code{dfl\_s2vd}}\;
$u\leftarrow$ little-system solve of Alg.~\ref{alg:ltl} applied to $v$\;
$\phi_\mathrm{dfl}\leftarrow\sum_{n,i}u_{n,i}\,\psi_{n,i}$ \Comment{lift, \code{dfl\_vd2s}}\;
$r\leftarrow\rho-D\,\phi_\mathrm{dfl}$ \Comment{one application of $D$}\;
$(\phi_\mathrm{SAP},\,r)\leftarrow$ $n_\mathrm{cy}$ SAP cycles (Alg.~\ref{alg:sap}) applied to $r$, from $\delta=0$\;
$\phi\leftarrow\phi_\mathrm{dfl}+\phi_\mathrm{SAP}$\; \quad $D\phi\leftarrow\rho-r$\;
\Return $\phi$ and $D\phi$
\end{algorithm}

Because the little system is solved only to a finite tolerance, $M$ is not a fixed
linear map: its action depends, through the inner iteration, on the vector it is
applied to. The outer Krylov method is therefore a \emph{flexible} GCR (the
routine \code{fgcr\_gpu} in Fig.~\ref{f:dflsapgcr}) used at this level because the preconditioned
operator is non-Hermitian and the preconditioner is variable. In each
iteration, the correction $\phi_k=M\rho$ is computed by Alg.~\ref{alg:mop},
which also returns $D\phi_k$. The
new direction is orthogonalised against the previous ones and the residual is
updated,
\begin{equation}
v_k=D\phi_k-\sum_{l<k}(\chi_l,D\phi_k)\,\chi_l\,,\qquad
\chi_k=\frac{v_k}{\|v_k\|}\,,\qquad
\rho\leftarrow\rho-(\chi_k,\rho)\,\chi_k\,,
\label{eq:gcrstep}
\end{equation}
and $\phi_k$ is transformed with the same coefficients. After
$n_\mathrm{kv}$ directions, the correction $\sum_lc_l\phi_l$, with
$c_l=(\chi_l,\rho)$, is added to the solution and the iteration restarts
from the exact residual $\rho=\eta-D\phi$. The Krylov vectors are kept
in single precision; the sum $\sum_lc_l\phi_l$ is evaluated by a triangular
back-substitution. The convergence criterion uses either the $L_2$ or the maximum norm
(\code{istop}).

\paragraph{Precision policy}
The levels of the solver hierarchy run at different floating-point precisions.
CUDA implements IEEE 754 floating point numbers~\cite{cudafloat}. Here and in the following we refer to 
the 32bit representation as single precision and 64bit as double precision.
The SAP block solver, and the single-precision copy of the SW term from which its
block operators are built, operate in single precision, as does the GCR that
preconditions the little system. The little-system GCR itself is run in double
precision. In the outer solver, the source and the solution are double-precision
fields, whereas the Krylov vectors and the fields passed through the preconditioner
are single-precision spinors, and the deflation modes are stored as single-precision
spinors. The outer residual tolerance is thus enforced on
double-precision quantities, with single precision confined to the inner levels
of the hierarchy, where the looser tolerances of the preconditioning solves make
it adequate.

While the SAP algorithm is perfectly suited 
for the GPU architectures, the little system and its solution are more challenging.
Its much smaller size requires particular care in the implementation of the
solver and of the associated memory access, so that the full capabilities of the
GPUs are used efficiently.

\section{Memory layout}
OpenQCD has the array-of-structures layout common to many
lattice QCD codes. Structures like spinors or SU$(3)$ (link) matrices are defined
and ordered according to the ordering of the sites. This memory layout strategy
is known to be problematic in the vectorisation on GPUs, where (in NVIDIA terminology) coalesced access
between the 32 threads of a warp is needed\cite{progguide}.
It has been established
long ago that the first measure for a successful vectorisation is to change
the array-of-structures layout to one in which memory is ordered by spinor
component first and site second, so that consecutive addresses hold the same
component of consecutive sites, as warp-wide coalesced access requires. This
is sometimes called a structure-of-arrays layout.

The sites are arranged in the usual even-first order with a blocking allowing for 
some cache-related performance improvements. This is similar to the strategy
adopted in openQCD. From the point of view of the user, the precise 
underlying order is largely irrelevant as the package provides routines to relate the lexicographic 
index to the four components of the lattice grid and vice versa. For example,
to compute the lexicographic index of a point with Cartesian coordinates
$(x_0,x_1,x_2,x_3)$, time being the zeroth coordinate, we have

\begin{lstlisting}[style=ocode]
int index_global(int x0,int x1,int x2,int x3)
\end{lstlisting}

Computing this on the fly is more efficient on GPU architectures than the 
look-up tables the CPU code uses for this purpose.
To recover the coordinates from a lexicographic index, the inverse operation is also required

\begin{lstlisting}[style=ocode]
int index_lex_to_4d(int ix, int &x0,int &x1,int &x2,int &x3)
\end{lstlisting}
which translates the lexicographic \code{ix} to the Cartesian coordinates.

For the gauge links, three storage types are offered. The first is storing all nine
complex numbers of the $\mathrm{SU}(3)$ matrix. This is wasteful with memory as it does not
exploit the properties of the group which requires only eight real numbers for a 
unique parametrisation of such a matrix. However, openQCD also stores the angles
associated to boundary conditions in these matrices, allowing for efficient multiplications
with minimal need of parameter handling. There are two alternatives implemented, both
of which do currently only support the phases needed for periodic and anti-periodic 
boundary conditions of the fermions in time, but not the $\theta$ angles in the spatial
directions. The first is a two-row representation of the matrix, with the third row
being reconstructed when loaded\cite{Bunk:1984dw}. It is invoked with the compile-time
flag \code{SU3\_3RD\_ROW\_COMPRESSION}. The second option is an eight-parameter
representation based on Euler angles, available via \code{SU3\_EULER\_COMPRESSION}. The smaller memory footprint 
requires a higher computational effort in the reconstruction.
Note that for the deflated solver, most of the run time is typically spent in the solution of the
little system, which is not affected by these considerations. The SAP preconditioner, however,
gains from this improvement as do algorithms without deflation, like the conjugate gradient algorithm.

The gauge links are contained in structures \code{links\_dble\_t} with pointers to four arrays, one for
each of the four positive directions of the links, together with
a fifth array for the communication buffer. In each of the four arrays, the links
are ordered lexicographically the same way as the sites, again in the structures of arrays style, 
with all $V$ entries of the first component, followed by those of the second, and so on.
This is different from the links in the eight directions being attached to the odd sites in
the openQCD CPU layout. To facilitate the access of the link and the spinor data, loading and writing
routines are in place. For example, if \code{dlinks} is the array containing the links
in one of the four directions, the routines for loading and writing the $\mathrm{SU(3)}$ matrix associated with
the site \code{iy} into, or from, the standard openQCD structure \code{link} are

\begin{lstlisting}[style=ocode]
void loadSU3_dble(int iy,su3_field_dble* dlinks,su3_dble* link)

void setSU3_dble(int iy,su3_field_dble* dlinks,su3_dble* link)
\end{lstlisting}
These functions perform, if needed, the decompression on the fly including the minus sign on the last time
slice for the temporal links in the case of anti-periodic boundary conditions of the fermions.

\subsection{Little system}

The little Dirac operator is the restriction of the Dirac operator to the set of all $N_s\times V_\mathrm{dfl}$
vectors. For the preconditioner, the function \code{dfl\_s2vd\_gpu()} maps a spinor to the complex
vectors of coefficients of the block modes, while \code{dfl\_vd2s\_gpu()} maps them
back to the full space.
The vectors of the little system are ordered even-first in the lexicographic block index and so
are the diagonal parts of the little Dirac operator. For the latter, the $N_s\times N_s$ matrices
are ordered similarly to the full Dirac operator one component for the full local lattice after another.
Since symmetric even-odd preconditioning is used, for each hopping term between blocks $n$ and $m$ only the product $A_{nn}^{-1} A_{nm}$ has 
to be stored. Thus, for each of the $V_\mathrm{dfl}$ blocks and each of the eight directions, there is an  $N_s \times N_s$  complex matrix. In memory,
the block index is lexicographic, even first. The slowest index in this storage is the direction, then
the site and finally the indices of the vectors.
The leading dimension of the matrix storage is chosen to avoid bank conflicts.

The little system is preconditioned using the Dirac operator in the space of the $N_s$
global vectors from which the block vectors are constructed. The inversion of this
$N_s\times N_s$ matrix is one of the few computations still done on the CPU. This is done once for 
each gauge field and parameter set, at the beginning of the solver, and
the result is immediately transferred to the GPU and used throughout the iterations.

\subsection{Memory usage}
Compared to their computational capabilities, GPUs have a relatively small memory such that total memory
consumption does become an issue. We therefore list the memory footprint
of the main routines in Table~\ref{tab:mem}. Here we give as an example
a local lattice of $24\times64^3$ sites, a size which
fits on a current NVIDIA GH200 card.

\begin{table}[t]
    \begin{center}
    \setlength{\tabcolsep}{5pt}
    \begin{tabular}{lcc}
        \toprule
 & Bytes per site & total [GiB] \\
        \midrule
gauge field (double)& 576 & 3.4 \\
diagonal of Dirac (double) & 576 &  3.4  \\
field strength tensor & 432 & 2.5 \\
\midrule
gauge field + diagonal of Dirac (single) & 576 & 3.4 \\
SAP work space & 192 & 1.1 \\
gauge field + diagonal of Dirac (single, SAP layout) & 576 & 3.4 \\
GCR float space$^\dagger$ & $(2n_\mathrm{kv}+3)\,96$ & 10.7\\
GCR double space & 384 & 2.25 \\
\midrule
dfl modes & $96 N_s $ & 13.5 \\
little system float  & $72 N_s^2 V_\mathrm{dfl}/V$ & 0.5 \\
little system double  & $(176N_s^2+16N_s) V_\mathrm{dfl}/V$ & 1.2 \\
vfields & $32 N_s^2  V_\mathrm{dfl}/V$ & 0.2\\
double work space &  $32 (n_\mathrm{kv}+3)N_s  V_\mathrm{dfl}/V$ &0.3\\
float work space &  $16 (n_\mathrm{max}+2)N_s  V_\mathrm{dfl}/V$ &0.15\\
\midrule
sum (peak concurrent)      & & 35.2 \\
        \bottomrule
    \end{tabular}
\end{center}
\caption{\label{tab:mem}Memory footprint of the deflated solver.
We only give the large allocations and neglect, e.g., communication buffers.
In the right column we give as an example a local $24\times 64^3$ lattice ($V$ sites)
with $N_s=24$ deflation vectors per block and block size $4^3\times 8$, so that
$V_\mathrm{dfl}/V=1/512$; the Krylov dimension of the outer GCR is
$n_\mathrm{kv}=8$, and the double and float work spaces of the deflation projection
use the parameters $n_\mathrm{kv}=28$ and $n_\mathrm{max}=32$ of the
deflation-projection solve.\\
$^\dagger$The GCR floating-point space shares its memory with the deflation-mode
workspace and is therefore not counted in the sum: during the generation of the
deflation subspace, a workspace of the size of the deflation modes is needed,
which is afterwards occupied by the GCR floating-point space. The sum in the
last row is the peak concurrent footprint, in which this shared memory is
counted only once.}
\end{table}

Note that efficient use of the GPU hardware is easier to
achieve the larger the local volume. This leads to a change in optimal
run parameters for the solver. As can be seen from Table~\ref{tab:mem}, e.g.,
the size of the Krylov space is an important contribution to the full memory
footprint. Since the total iteration count of the outer solver is usually moderate,
typically 20 to 60, a large value of $n_\mathrm{kv}$ often does not reduce this
number substantially. Note, however, that our
choice of $n_\mathrm{kv}=8$ might have an impact on the stability of the solver in the case
of particularly challenging configurations. On the 
other hand, reducing the number of GPUs used in the solution of the
system can lead to a significant speed-up. It is therefore advisable
to test the dependence of the time-to-solution and try to
find the minimum number of GPUs on which the computation
can be performed. A tool for the systematic optimisation of these and the other
solver parameters, based on Gaussian-process Bayesian optimisation, is described
in \ref{app:hyperparameter-optimization}.

  \section{Communication}
\label{sec:communication}

Lattice QCD on a distributed machine requires frequent exchange of field data
between neighbouring sub-volumes as well as global reductions. In the original openQCD code, this
communication is implemented in several modules close to the corresponding
physics operation. In the GPU port, the MPI~\cite{mpi40} transport itself is concentrated in
a common communication layer. In each module it is still defined how boundary data 
is packed and how received data enter an operator, but the MPI requests,
communication buffers, and start/wait operations are handled centrally.
Contrary to recent versions of the CPU code, shared-memory threading using OpenMP~\cite{openmp} is not used on the GPU hardware and 
is disabled on the host CPU by setting the number of corresponding threads to one. 

The communication layer requires CUDA-aware MPI as the code passes device pointers
directly to MPI.
The actual transfer path is then determined by the MPI implementation and the
machine: intranode exchanges may use the local GPU interconnect, while
internode exchanges depend on the network stack and may benefit from GPUDirect
RDMA~\cite{gpudirect} when it is available.

\subsection{Topology\label{sec:topology}}

The lattice decomposition is inherited from openQCD. The global lattice is
distributed over a four-dimensional grid of MPI processes, so that each process
owns a local sub-volume. Halo exchanges are nearest-neighbour communications with
up to eight partners, corresponding to the negative and positive faces in each
of the four lattice directions. If the process grid is not decomposed in a given
lattice direction, no nearest-neighbour MPI exchange is needed in that
direction.

\begin{figure}[t]
  \centering
  \resizebox{\textwidth}{!}{\begin{tikzpicture}[
  x=1cm,
  y=1cm,
  rank/.style={
    circle,
    draw=blue!55!black,
    fill=blue!16,
    minimum size=5.5mm,
    inner sep=0pt,
    font=\scriptsize
  },
  block/.style={draw=blue!55!black,fill=blue!5,line width=.7pt},
  local/.style={very thick,teal!70!black},
  remote/.style={thick,dashed,black!60},
  wrap/.style={remote},
  axis/.style={-{Latex[length=1.8mm]},black!70}
]
  \foreach \x in {0,3,6,9} {
    \path[block] (\x-.45,-.45) rectangle (\x+1.45,2.85);
    \path[block] (\x-.45,3.95) rectangle (\x+1.45,7.25);
  }

  \foreach \x in {0,3,6,9} {
    \foreach \yy in {0,.8,1.6,2.4} {
      \draw[local] (\x,\yy) -- (\x+1,\yy);
    }
    \foreach \yy in {0,.8,1.6} {
      \draw[local] (\x,\yy) -- (\x,{\yy+.8});
      \draw[local] (\x+1,\yy) -- (\x+1,{\yy+.8});
    }
    \foreach \yy in {4.4,5.2,6.0,6.8} {
      \draw[local] (\x,\yy) -- (\x+1,\yy);
    }
    \foreach \yy in {4.4,5.2,6.0} {
      \draw[local] (\x,\yy) -- (\x,{\yy+.8});
      \draw[local] (\x+1,\yy) -- (\x+1,{\yy+.8});
    }
  }

  \foreach \yy in {0,.8,1.6,2.4,4.4,5.2,6.0,6.8} {
    \draw[remote] (1,\yy) -- (3,\yy);
    \draw[remote] (4,\yy) -- (6,\yy);
    \draw[remote] (7,\yy) -- (9,\yy);
  }
  \foreach \x in {0,1,3,4,6,7,9,10} {
    \draw[remote] (\x,2.4) -- (\x,4.4);
  }

  \foreach \x/\base in {0/0,3/8,6/16,9/24} {
    \foreach \yy/\offset in {0/0,.8/2,1.6/4,2.4/6} {
      \pgfmathtruncatemacro{\rankleft}{\base+\offset}
      \pgfmathtruncatemacro{\rankright}{\base+\offset+1}
      \node[rank] at (\x,\yy) {\rankleft};
      \node[rank] at (\x+1,\yy) {\rankright};
    }
  }
  \foreach \x/\base in {0/32,3/40,6/48,9/56} {
    \foreach \yy/\offset in {4.4/0,5.2/2,6.0/4,6.8/6} {
      \pgfmathtruncatemacro{\rankleft}{\base+\offset}
      \pgfmathtruncatemacro{\rankright}{\base+\offset+1}
      \node[rank] at (\x,\yy) {\rankleft};
      \node[rank] at (\x+1,\yy) {\rankright};
    }
  }

  \node[font=\small\bfseries] at (.5,3.25)  {node 0};
  \node[font=\small\bfseries] at (3.5,3.25) {node 1};
  \node[font=\small\bfseries] at (6.5,3.25) {node 2};
  \node[font=\small\bfseries] at (9.5,3.25) {node 3};
  \node[font=\small\bfseries] at (.5,7.90)  {node 4};
  \node[font=\small\bfseries] at (3.5,7.90) {node 5};
  \node[font=\small\bfseries] at (6.5,7.90) {node 6};
  \node[font=\small\bfseries] at (9.5,7.90) {node 7};

  \foreach \yy in {0,.8,1.6,2.4,4.4,5.2,6.0,6.8} {
    \draw[wrap] (0,\yy) -- (-1.05,\yy);
    \draw[wrap] (10,\yy) -- (11.05,\yy);
  }
  \foreach \x in {0,1,3,4,6,7,9,10} {
    \draw[wrap] (\x,0) -- (\x,-1.05);
    \draw[wrap] (\x,6.8) -- (\x,7.55);
  }

  \draw[axis] (-.55,-1.65) -- (10.55,-1.65)
    node[midway,below,font=\small] {$n_0$ process coordinate};
  \draw[axis] (-1.75,-.45) -- (-1.75,7.25)
    node[midway,left,font=\small] {\rotatebox{90}{$n_2$ process coordinate}};

  \begin{scope}[yshift=-1.2cm]
  \node[font=\small,align=left,anchor=west] at (12.0,6.80)
    {\textbf{Two-dimensional blocking}\\
     \texttt{NPROC0}=8, \texttt{NPROC2}=8\\
     \texttt{NPROC0\_BLK}=2, \texttt{NPROC2\_BLK}=4\\[1mm]
     four blocks along $n_0$; two along $n_2$\\
     block size: $2\times4=8$ ranks = one eight-GPU node\\
     ranks are consecutive within each block};
  \draw[local] (12.0,4.15) -- (12.85,4.15);
  \node[font=\scriptsize,anchor=west] at (13.05,4.15)
    {nearest-neighbour interface inside a block};
  \draw[remote] (12.0,3.60) -- (12.85,3.60);
  \node[font=\scriptsize,anchor=west] at (13.05,3.60)
    {nearest-neighbour interface across a block or periodic boundary};
  \node[font=\scriptsize,align=left,anchor=west] at (12.0,1.90)
    {circle: MPI rank and paired GPU\\
     square: one logical process block};
  \end{scope}
\end{tikzpicture}}
  \caption{Two-dimensional schematic of process blocking. An \(8\times8\)
  process grid in the \((n_0,n_2)\) plane is partitioned with
  \(\code{NPROC0\_BLK}=2\) and \(\code{NPROC2\_BLK}=4\). Each
  \(2\times4\) block represents one node with eight GPUs and contains the
  eight consecutive ranks assigned to those GPUs. Solid segments show logical nearest-neighbour halo exchanges local to a node; dashed segments cross a block or periodic boundary.}
  \label{fig:nproc-block-topology}
\end{figure}
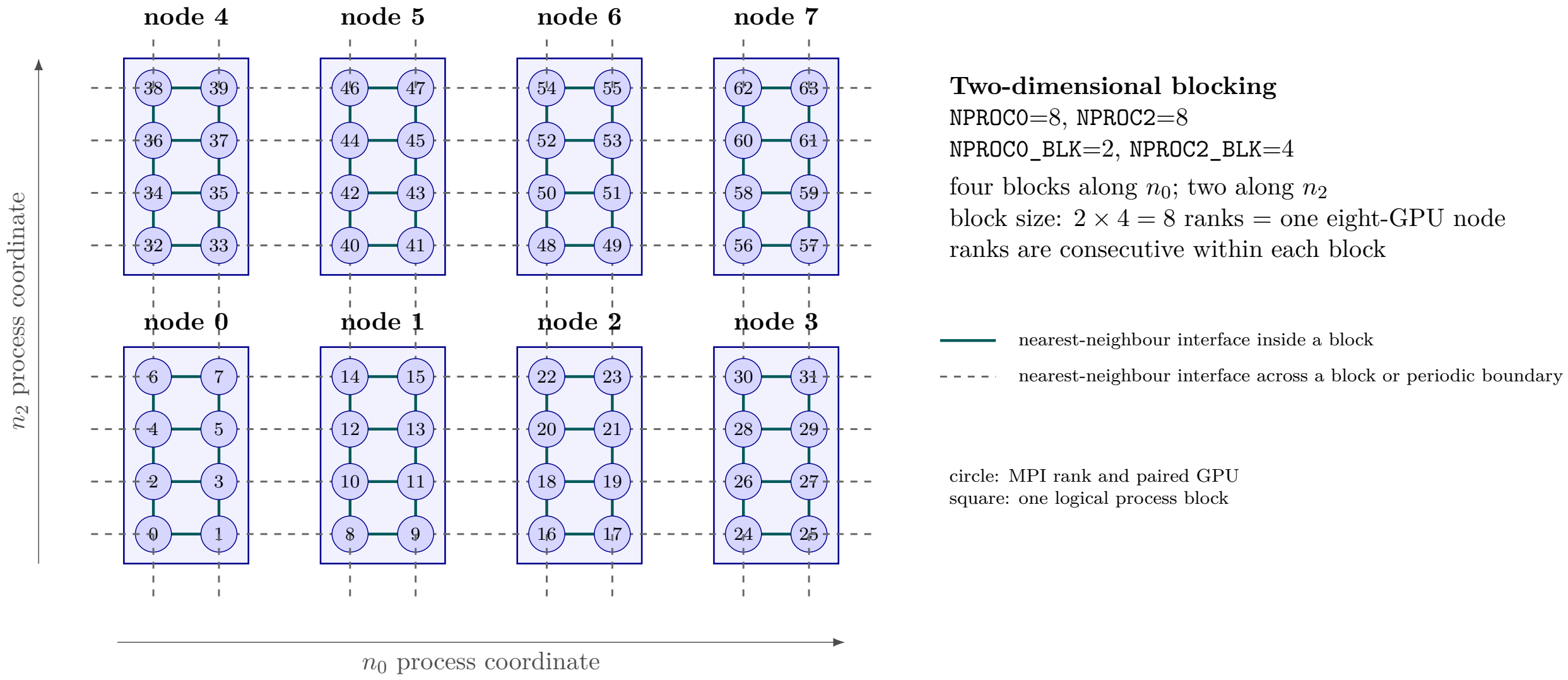

Topology-aware placement begins with the original openQCD process-block
parameters \code{NPROC0\_BLK} through \code{NPROC3\_BLK}. They partition the
logical four-dimensional process grid into blocks and number the ranks within
each block consecutively, see Fig.~\ref{fig:nproc-block-topology}. If the product
 of the block dimensions matches the number of ranks per
node, and assuming the MPI launcher places consecutive ranks on a
node, adjacent lattice sub-volumes are kept on that node. For
example, a node with eight GPUs, operated with one MPI rank per GPU, is matched
by a process block containing eight ranks. This
reduces avoidable network hops and allows the corresponding on-node halo
exchanges to use the local GPU interconnect, such as NVLink~\cite{nvlink} or other local transports, where it is
available.

Device assignment is based on the rank local to a node. The processes resident on a
node are identified by splitting the global communicator into a node-local
communicator; each process then
selects the CUDA device whose index equals its rank in that node. If
more than one CUDA device is visible, the code checks that the number of local
MPI processes does not exceed the number of devices. If the compile flag 
\code{WITHHWLOC} has been set, \code{hwloc}~\cite{broquedis:inria-00429889} 
queries the CPU set associated with that CUDA device and
binds the MPI process to it. Thus, on NUMA (Non-Uniform Memory Access) systems, each rank is pinned to the
CPU/NUMA domain local to its paired GPU, rather than relying solely on an
externally supplied CPU placement.

Compiled with the flag \code{AFFINITYREPORT}, the program reports the
global rank, host name, CPU core, CUDA device, and locality information. These
diagnostics do not affect the numerical result, but they make the placement of
MPI ranks visible, which is an important factor in communication performance.

\subsection{Halo-exchange layer and payloads}
\label{sec:halo-layer-payloads}

All communications and in particular halo exchanges pass through a common 
interface rather than being coded
separately in each module. The interface provides operations to start an
exchange and later wait for it, either for all active faces of an exchange type
or for a single face direction. It also provides access to the send and receive
buffers associated with an exchange.

\begin{table}[t]
\centering
\footnotesize   \setlength{\tabcolsep}{3pt}
\begin{tabular}{lll>{\raggedright\arraybackslash}p{0.31\linewidth}}
  \hline
Exchange type & Payload & Dirs. & Buffer / dispatch \\
\hline

\code{EXCH\_WEYL\_FLT} &
Weyl spinor &
 8 &
Shared, disjoint per face; all directions independently \\

\code{EXCH\_WEYL\_HALF\_FLT} &
Half-volume Weyl &
 8 &
Shared, disjoint per face; all directions independently \\

\code{EXCH\_WEYL\_DBLE} &
Weyl spinor &
 8 &
Shared, disjoint per face; all directions independently \\

\code{EXCH\_SU3\_FIELD\_HALF\_DBLE} &
gauge-link &
 4 &
Persistent receive storage (link field); shared send \\

\code{EXCH\_DFL\_VEC\_HALF\_DBLE} &
Deflation-vector &
 8 &
Shared, disjoint per face; all directions independently \\

\code{EXCH\_DFL\_VEC\_HALF\_FLT} &
Deflation-vector &
 8 &
Shared, disjoint per face; all directions independently \\

\code{EXCH\_DFL\_WEYL\_DIR\_FLT} &
Directional Weyl deflation &
 8 &
Shared, reused per dimension; one dimension at a time \\

\code{EXCH\_DFL\_WEYL\_DIR\_DBLE} &
Directional Weyl deflation &
 8 &
Shared, reused per dimension; one dimension at a time \\

\code{EXCH\_STAP\_FIELD\_DBLE} &
Staple-field &
 8 &
Persistent receive storage (staple field); shared send \\

\code{EXCH\_FRC\_FIELD\_HALF\_DBLE} &
Force-field &
 4 &
Persistent send storage (force field); shared receive \\

\code{EXCH\_FTENSOR1\_DBLE} &
Field-strength tensor, first stage &
 6 &
Shared, common origin; one direction at a time \\

\code{EXCH\_FTENSOR2\_DBLE} &
Field-strength tensor, second stage &
 6 &
Shared; one direction at a time \\

\hline
\end{tabular}
\caption{Catalogue of nearest-neighbour halo-exchange payloads handled by the
GPU communication layer. The ``Dirs.'' column gives the number of active
face-directions for the exchange. The final column summarises whether the
per-face buffers are distinct, whether the exchange must be issued one
dimension at a time, and whether the field's own device storage is used for
sending or receiving.}
\label{tab:exch-types}
\end{table}

The MPI requests are persistent. For each exchange type and active face, the
send and receive requests are constructed once during initialisation from the
buffer address, message size, data type, and neighbouring rank. They are then
reused by starting and completing the same requests repeatedly. 

We reworked buffer management so that each exchange type can either use a
subregion of a centralised device-resident buffer or retain persistent buffers
in field-owned storage. During initialisation, the code allocates one shared
send and one shared receive 
buffer as required by the registered exchange types. Exchanges that require MPI
requests to retain a stable field address instead use the storage of the field
itself for sending or receiving. This includes the gauge-link, staple, and
fermion-force exchanges.

The exchange types differ in payload and buffer layout. For the
Weyl-spinor and deflation-vector exchanges, the shared buffers are divided into
distinct regions, one per face. All active directions can therefore be started
with one call, while individual faces can still be waited on separately. For the
directional Weyl exchanges used in the construction of the little Dirac
operator, the two faces of each lattice dimension share a buffer region. These
exchanges are therefore issued one dimension (two faces) at a time. The field-tensor
exchanges follow the same one-at-a-time pattern.

Packing and unpacking are deliberately kept outside the central transport
layer. Before a face is sent, CUDA kernels gather the relevant boundary data
into the send buffer. After the MPI wait, boundary kernels consume the received
data. These kernels remain specific to the field and operator, because the
layout of spinors, gauge links, forces, and deflation vectors is different. The
central layer moves buffers and manages MPI requests; the physics modules define
which data those buffers contain and how the received halos contribute to the
local result.

\subsection{Communication progress and overlap}
\label{sec:progress-overlap}

The persistent requests can be driven in several ways, selected at compile
time. In the blocking strategy (\code{BLOCKINGCOMMS}), mainly useful as a simple reference or debugging
mode, the start of an exchange is immediately followed by the wait. In the
non-blocking strategy (\code{NONBLOCKINGCOMMS}), the exchange is started, other work proceeds, and the wait
is issued later. In the threaded non-blocking strategy (\code{THREAD\_NONBLOCKINGCOMMS}), the starting and polling
of requests are assigned to helper threads. This can improve progress on
systems where the MPI library does not advance transfers independently, but it
requires MPI support for concurrent calls from multiple threads.

Synchronisation between CUDA kernels and MPI calls is required. Since the buffers
passed to MPI are filled by GPU kernels, MPI must not read the send buffer
before the packing kernel has completed. Similarly, kernels that use received
data must not start before the MPI receive is complete. The code provides two
synchronisation modes. The conservative mode synchronises the whole device
around MPI calls. With \code{SCOPED\_GPU\_MPI\_SYNC}, the pre-transfer
synchronisation is limited to the default stream and the post-transfer device
synchronisation is omitted. This reduces unnecessary waiting when unrelated work
is present, while preserving the ordering needed for the communication buffers.

The non-blocking modes allow communication to be placed between two parts of an
operator. The common pattern is to start the halo exchange, compute the
contribution from interior sites while the transfer is in progress, and then
wait for the halo before applying the boundary contribution. Since the interface
also supports waits for single face directions, the boundary term for one
direction can be evaluated as soon as that direction has arrived.

For the application of kernels like the little operator, the
directional contributions are fused into a single kernel launch rather than
issued as separate per-direction kernels. Since this fusion can make threads
handling different directions write to the same memory location, the
accumulation is done atomically to avoid the resulting race condition. This
reduces the overhead of many small directional kernel launches.

Our port includes diagnostics that check both the communication setup and its
performance. With \code{COMM\_SELFTEST}, initialisation reports the neighbour
map, the amount of node-local communication, whether local ranks are contiguous,
and simple bandwidth measurements using GPU buffers. The test distinguishes
intra-node and inter-node paths and reports an overall pass, warning, or failure
verdict. The dedicated program \code{check\_comm\_gpu} measures effective
bandwidth for selected halo exchanges, the latency of a global reduction, and
the amount of communication exposed in \code{Awhat} by comparing the full
operator time with compute-only and communication-only timings.

  \section{Validation and testing}
\label{sec:validation}

The GPU implementation changes several low-level aspects of openQCD: the field
layout, the implementation of the Dirac and SAP kernels, the storage of the
little Dirac operator, the handling of halo data, and the execution of solver
work on accelerators. The purpose of the validation strategy is therefore to
show that these changes preserve the behaviour of the reference openQCD
implementation.

\begin{table}[t]
\centering
\small
\begin{tabular}{>{\raggedright\arraybackslash}p{0.23\linewidth}
                >{\raggedright\arraybackslash}p{0.48\linewidth}
                >{\raggedright\arraybackslash}p{0.21\linewidth}}
\toprule
Module & Representative openQCD checks & Role for the GPU port \\
\midrule
Dirac operator &
Gauge covariance, plane-wave action, Hermiticity, comparison of full,
even-odd, block, and boundary operators &
Mathematical reference for Wilson-Dirac kernels \\
SW term and Pauli algebra &
Allocation, assignment, inversion, gauge covariance, Abelian background
fields, determinants and exponentials of Pauli matrices &
Reference for clover/SW data and local spin algebra \\
Gauge action and forces &
Gauge and translation invariance, Abelian background fields, force-action
consistency, numerical accuracy of actions and forces &
Reference for gauge observables and force terms \\
SAP, deflation, little Dirac operator &
Block solvers, SAP application, SAP--GCR, deflation geometry and subspace,
little-Dirac solvers and consistency checks &
Reference for the solver hierarchy ported to GPUs \\
Updates, Wilson flow, topology &
MD reversibility, Hamiltonian conservation, Wilson-flow convergence, gauge and
translation invariance of topological and Yang-Mills observables &
Broader consistency checks of openQCD algorithms \\
\bottomrule
\end{tabular}
\caption{Examples of checks already present in the
openQCD development tree. The GPU validation suite uses this CPU implementation
as the reference against which the port is compared.}
\label{tab:cpu-reference-checks}
\end{table}

\subsection{Numerical comparison criteria}
\label{sec:numerical-criteria}

The GPU kernels evaluate contractions, reductions, and stencil
terms in an order that can differ from the CPU code. In addition, fused
multiply-add instructions, MPI reduction trees, communication ordering, and
mixed single/double precision solver components can change the rounding path.
The relevant question is therefore whether the difference is consistent with
the precision and operation being tested.

For an output field or matrix \(y\), the typical comparison has the form
\begin{equation}
  \Delta =
  \|y_{\rm GPU}-y_{\rm CPU}\|
  \label{eq:gpu-cpu-difference}
\end{equation}
where the norm can be either an $L_2$ norm or the maximum componentwise deviation. In more detail, for the deflation-subspace and mode checks, the dominant metric is the uniform norm (i.e.\ the maximum componentwise deviation) of the CPU-GPU difference normalised by the root-mean-square of the reference vector.
Other checks use relative uniform norms or relative $L_2$ norms depending on whether the object under test is a spinor field, little-Dirac vector, force field, field tensor, or matrix block.

The thresholds for the checks of the various parts of the code are
chosen separately for single and double precision and for the different
algorithmic layers. They should not be interpreted as a priori mathematical
error bounds unless accompanied by a dedicated floating-point error analysis.

\begin{table}[t]
\centering
\small
\begin{tabular}{>{\raggedright\arraybackslash}p{0.35\linewidth}
                >{\raggedright\arraybackslash}p{0.35\linewidth}
                >{\raggedright\arraybackslash}p{0.20\linewidth}}
\toprule
Object & Comparison quantity & Typical enforced criterion \\
\midrule
Vector-field inner products and copies &
Relative difference of double inner products; exact round-trip copy
preservation &
\(10^{-14}\) or exact zero \\
Single-precision Dirac and operator checks &
Relative field or operator difference &
\(10^{-6}\)--\(10^{-5}\) \\
Double-precision Dirac and local operator checks &
Relative or maximum field difference &
\(10^{-13}\)--\(10^{-14}\) \\
Field tensor, Pauli/SW field, gauge action and force &
Relative or absolute CPU/GPU difference &
typically \(10^{-10}\) \\
Deflation and little-Dirac matrices/vectors &
Normalised matrix or vector difference &
\(10^{-6}\)--\(10^{-5}\) \\
SAP preconditioner &
Relative spinor-field difference after repeated SAP applications &
\(10^{-6}\) \\
SAP--GCR and deflated SAP--GCR &
Solver status over saved gauge configurations &
solver convergence requirement \\
\bottomrule
\end{tabular}
\caption{Representative numerical criteria used by the GPU development
checks. The thresholds are tolerances for the inspected
implementation and build modes.}
\label{tab:numerical-criteria}
\end{table}

\subsection{Layered tests of the GPU code}
\label{sec:gpu-validation-layers}

The GPU validation suite follows the structure of the port. It starts with
storage and transfer checks, then tests local physics kernels, then the
deflation and little-Dirac infrastructure, and finally the SAP and Krylov
solver levels. This ordering is important: agreement of a high-level solver is
only meaningful if the lower-level field layouts, communication buffers, and
operator applications have already been tested. In Table~\ref{tab:gpu-validation-layers}
an overview of the tests is given.

\begin{table}[t]
\centering
\small
\begin{tabular}{>{\raggedright\arraybackslash}p{0.23\linewidth}
                >{\raggedright\arraybackslash}p{0.34\linewidth}
                >{\raggedright\arraybackslash}p{0.33\linewidth}}
\toprule
Layer & Representative GPU checks & Quantity validated \\
\midrule
Layout and transfers &
\code{check\_vfields\_gpu}, \code{check\_SU3\_compression\_gpu} &
GPU vector-field allocation and copies; gauge-link storage and reconstruction \\
Dirac and SW kernels &
\code{check\_Dw}, \code{check\_Dw\_bulk}, \code{check\_sw\_term\_gpu} &
Wilson-Dirac, block Wilson-Dirac, and SW-term construction compared with CPU
paths \\
Gauge observables and forces &
\code{check\_f0}, \code{check\_frc0} &
Plaquette, field tensor, Pauli/SW field, gauge action, and gauge force \\
Deflation subspace and maps &
\code{check\_dfl\_subspace}, \code{check\_dfl\_modes\_gpu} &
Deflation modes, projection matrices, and spinor/coarse-vector conversions \\
Little Dirac infrastructure &
\code{check\_set\_Aw\_gpu}, \code{check\_set\_Awblk\_gpu},
\code{check\_set\_Awhop\_gpu}, \code{check\_set\_Awhat\_gpu},
\code{check\_Aw\_gpu} &
Construction and application of \(A_w\), \(\hat A_w\), block matrices, hopping
terms, projections, and little-system solvers \\
SAP and Krylov solvers &
\code{check\_sap}, \code{check\_sapgcr}, \code{check\_dflsapgcr} &
Direct SAP CPU/GPU agreement and solver-success status over saved gauge
configurations \\
Communication diagnostics &
\code{check\_comm\_gpu} &
Halo-exchange bandwidth, GPU-buffer allreduce timing, and exposed
communication in \(\hat A_w\) \\
\bottomrule
\end{tabular}
\caption{Layered structure of the GPU validation suite. The checks are
ordinary development programs in \code{gpu/devel} and are built through the
\code{gpu/devel/Makefile}.}
\label{tab:gpu-validation-layers}
\end{table}

\subsection{Continuous integration as verification infrastructure}
\label{sec:ci-validation}

Continuous integration is used here as a verification tool. Each change to the
GPU branch can be built and tested automatically on a GPU-equipped runner,
using the same check programs that are available to a developer from the
\code{gpu/devel/Makefile}. The CI workflow therefore does not define a separate
validation procedure; it automates repeated execution of the ordinary
development checks.

The typical local sequence is to regenerate the input files with
\code{make infiles}, build the programs with \code{make}, and run the checks
with \code{make runtests}. The latter runs the programs listed in the Makefile
whose names start with \code{check\_}. Some solver
and communication checks require saved gauge configurations; in the present CI
these are copied from local storage into \code{gpu/devel/cnfg}. Apart from
these configuration files, the validation programs and their input-generation
machinery are part of the source tree.

The advantage of the CI setup is that it tests interactions between
compile-time and run-time choices. The present matrix covers boundary
conditions, the SW-term variant, gauge-link storage, two-rank process-grid
orientation, and the communication implementation. Its size is limited by the
available GPU resources. The same structure can be extended to additional GPU
architectures, larger local volumes, multi-node runs, more MPI decompositions,
or scheduled performance and profiling jobs when sufficient resources are
available.

\begin{table}[t]
\centering
\small
\begin{tabular}{ll}
\toprule
Axis & Values\\
\midrule
Boundary condition &
\code{bc=0,3}  \\
SW term &
\code{isw=0,1}  \\
Gauge-link storage &
none, Euler compression, third-row compression  \\
MPI geometry &
temporal two-rank, spatial two-rank \\
Communication mode &
non-blocking, threaded non-blocking  \\
\bottomrule
\end{tabular}
\caption{CI matrix used for GPU testing. The full matrix contains
\(2\times2\times3\times2\times2=48\) jobs. Since each job runs 19 check
programs, a complete workflow contains 912 check-program invocations.}
\label{tab:ci-matrix}
\end{table}

\section{Performance}
\label{sec:performance}

The performance results are organised in two stages. We first use the
improved Wilson-Dirac operator \(D_{\rm w}\) as a deliberately simple probe of the
nearest-neighbour communication layer. It isolates the effect of the process
grid and of the exposed halo surface without the changing iteration history of
a Krylov solver. We then turn to the deflated SAP--GCR solver, where the
communication pattern also includes global reductions and the work is spread
over the SAP and little-system levels. The time-to-solution of the full
solver is the relevant quantity for practical simulations, but it consequently requires a more careful
interpretation of scaling curves.

The performance campaign targets the JUPITER Booster and Leonardo Booster
systems, identified in Table~\ref{tab:benchmark-platforms}.
The two platforms provide a comparison across GPU generations and system scales: 
JUPITER represents a modern GH200-based architecture, whereas Leonardo provides a mature, earlier-generation accelerator configuration.

Each run uses one MPI process per GPU with a
CUDA-aware MPI installation. The campaign included both the \code{NONBLOCKINGCOMMS}
and \code{THREAD\_NONBLOCKINGCOMMS} communication configurations. The latter
uses a pool of communication helper threads and requires MPI support for concurrent calls
(\code{MPI\_THREAD\_MULTIPLE}).
The compile-time parameter {\code{OQCD\_NUM\_COM\_THREADS}} sets the number of
threads in this pool; it is not a count of decomposed directions. Its optimal
value depends on the MPI implementation, rank and CPU binding, and workload.
For the threaded JUPITER campaign, it was tuned to two.

\begin{table}[bt]
\centering
\small
\setlength{\tabcolsep}{4pt}
\renewcommand{\arraystretch}{1.15}
\begin{tabular}{>{\raggedright\arraybackslash}p{0.22\linewidth}
                >{\raggedright\arraybackslash}p{0.35\linewidth}
                >{\raggedright\arraybackslash}p{0.35\linewidth}}
\toprule
 & JUPITER Booster~\cite{jupiter-hardware} & Leonardo Booster~\cite{leonardo-hardware} \\
\midrule
Hosting centre & JSC, Forschungszentrum J\"ulich, Germany & CINECA, Bologna Technopole, Italy \\
\addlinespace
CPUs per node & 4 NVIDIA Grace, 72 cores each & 1 Intel Xeon Platinum 8358, 32 cores \\
Host memory per node & $4\times120$~GB LPDDR5X & 512~GB DDR4 \\
\addlinespace
GPUs per node & 4 NVIDIA Hopper (GH200) & 4 NVIDIA Ampere (custom A100) \\
Memory per GPU & 96~GB HBM3 & 64~GB HBM2e \\
GPU interconnect & NVLink 4 & NVLink 3 \\
\addlinespace
Network links per node & $4\times200$~Gbit/s InfiniBand NDR200 & $4\times100$~Gbit/s InfiniBand HDR100 \\
Network topology & Dragonfly+ & Dragonfly+ \\
\bottomrule
\end{tabular}
\caption{Compute-node hardware of the benchmark platforms. }
\label{tab:benchmark-platforms}
\end{table}

For strong scaling, with a fixed global problem, we define
\begin{equation}
 S(P) = \frac{T(P_0)}{T(P)}, \qquad
 \eta(P) = \frac{P_0}{P} S(P),
 \label{eq:strong-scaling-definitions}
\end{equation}
where T is the timing on the operator under investigation, \(P\) is the number of GPUs and \(P_0\) is the smallest measured
allocation. For weak scaling, the local volume is held fixed, and the useful
quantity is the time per local unit of work, \(t_{\rm loc}\). Its efficiency
is therefore \(\eta_{\rm weak}(P)=t_{\rm loc}(P_0)/t_{\rm loc}(P)\). These
definitions are applied only to runs with identical numerical and algorithmic
parameters. 

\subsection{Wilson-Dirac operator: a communication baseline}
\label{sec:performance-dw}
The \(D_{\rm w}\) benchmark fixes the local lattice to \(32^4\) and enlarges
the global lattice by increasing the MPI grid.
 The weak-scaling campaign
contains one-, two-, three-, and four-dimensional decompositions. These are
not distinct communication modes: they expose, respectively, one, two, three,
and four pairs of nearest-neighbour faces, and therefore test how the halo
surface and number of active neighbours affect the same non-blocking
communication path. In all cases the process blocks of Sec.~\ref{sec:topology} are matched to 
the four-GPU compute nodes: they form a \(2\times2\) arrangement of ranks
when two or more directions are decomposed, and are aligned with the single
decomposed direction in the one-dimensional cases.

\begin{figure}[bt]
  \centering
  \begin{subfigure}[b]{\textwidth}
    \centering
    \includegraphics[width=0.9\linewidth]{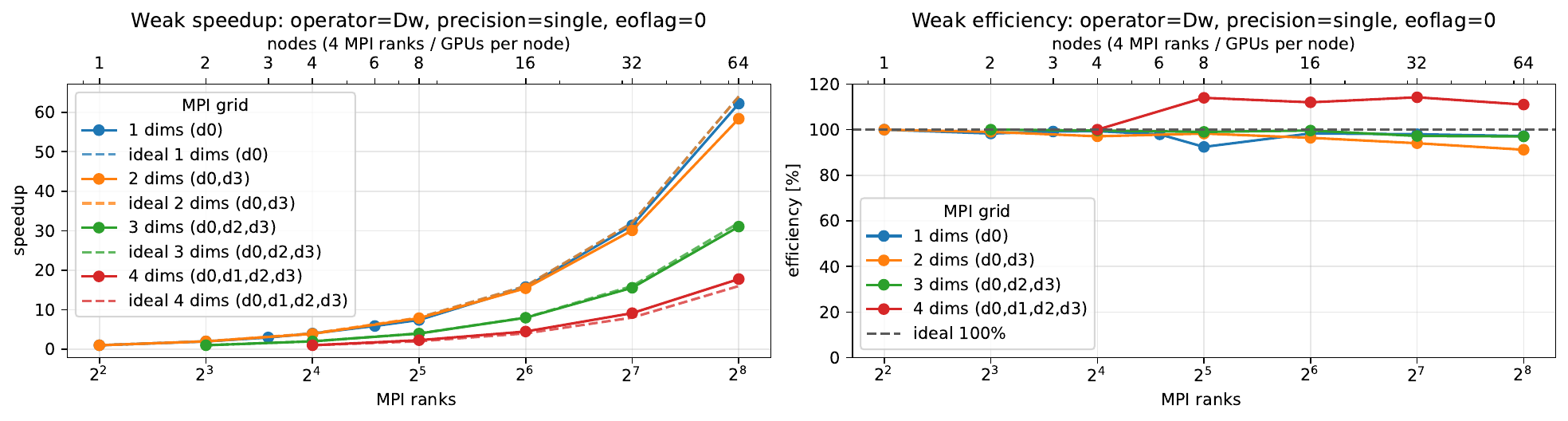}
    \caption{JUPITER: single precision.}
    \label{fig:weak-dw-jupiter-single}
  \end{subfigure}
  \par\medskip
  \begin{subfigure}[b]{\textwidth}
    \centering
    \includegraphics[width=0.9\linewidth]{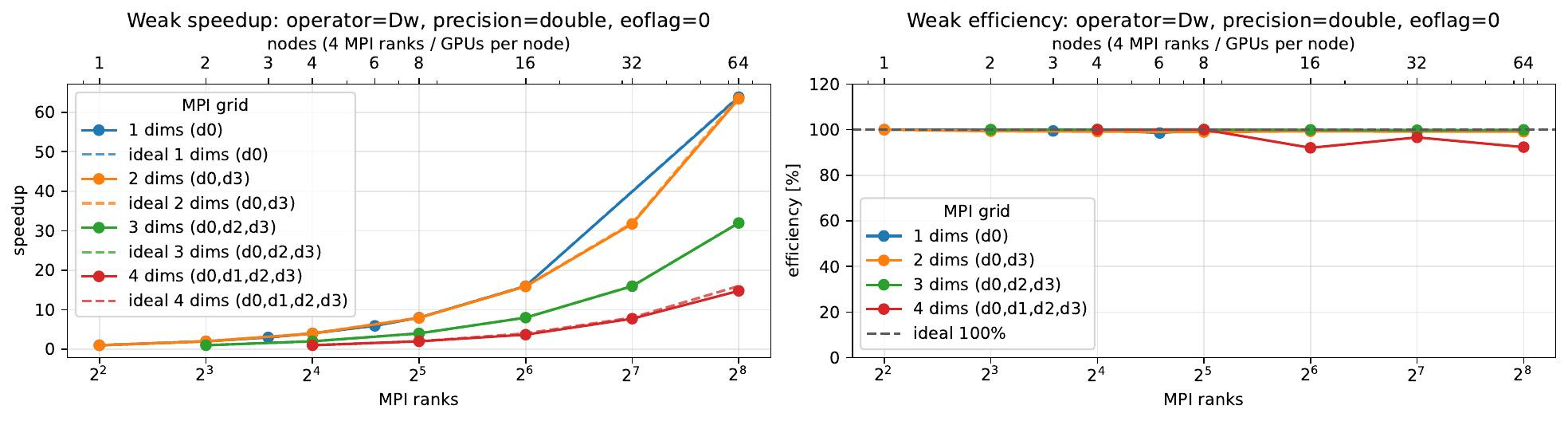}
    \caption{Leonardo: double precision.}
    \label{fig:weak-dw-leonardo-double}
  \end{subfigure}
  \caption{Weak scaling of the \(D_{\rm w}\) benchmark on JUPITER in single
  precision (top) and Leonardo in double precision (bottom). The left and
  right columns show weak speedup and efficiency, respectively. All panels
  use a fixed local lattice of \(32^4\). Solid curves
  distinguish MPI grids with one to four decomposed directions. Dashed curves
  in the left column and the horizontal dashed line at 100\% in the right
  column indicate ideal weak scaling.}
  \label{fig:weak-dw-scaling}
\end{figure}

Figure~\ref{fig:weak-dw-scaling} reports the current
\code{NONBLOCKINGCOMMS} measurements. With the two-thread setting selected
for JUPITER, the \code{THREAD\_NONBLOCKINGCOMMS} configuration is
competitive with the nonthreaded implementation and can be faster for selected
process grids. This comparison must be retuned for any different CUDA-aware MPI
implementation or rank placement and is clearly machine dependent.

Each parallel configuration is normalised to the smallest MPI allocation
compatible with its process-grid topology. Since the campaign starts from one
full node (four GPUs), the one-dimensional decomposition is normalised at the
\(4\times 1\times 1\times 1\) process grid.

For single precision, the \(D_{\rm w}\) throughput is
\(5.44\)--\(5.60\)~Tflop/s for one-dimensional decomposition (4--256 GPUs),
\(5.10\) to \(4.65\)~Tflop/s for two-dimensional decomposition (4--256 GPUs),
\(4.50\)--\(4.63\)~Tflop/s for three-dimensional decomposition (8--256 GPUs),
and \(3.50\)--\(3.60\)~Tflop/s for four-dimensional decomposition
(32--256 GPUs).
The lower absolute rate for multidimensional decompositions is consistent with the larger halo
surface and greater number of face exchanges at fixed local volume. 

\begin{figure}[bt]
  \centering
  \begin{subfigure}[b]{\textwidth}
    \centering
    \includegraphics[width=0.8 \textwidth]{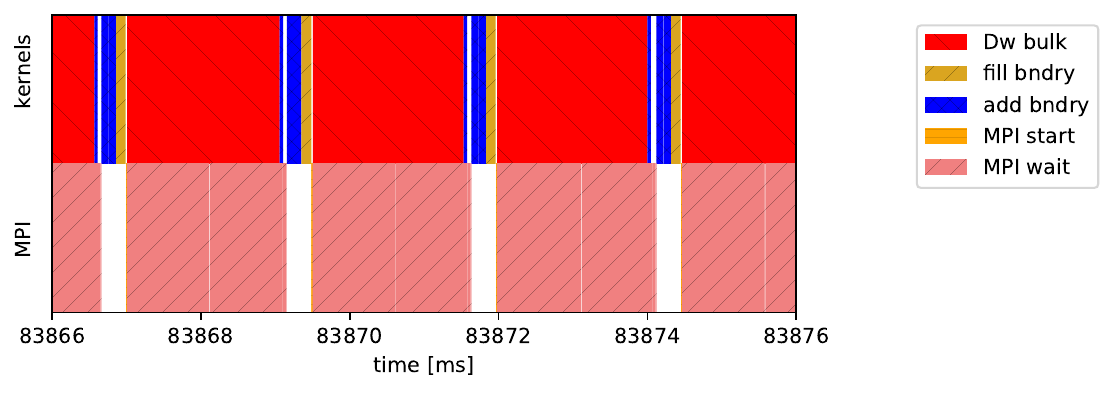}
    \caption{\code{NONBLOCKINGCOMMS}, three-dimensional process grid.}
  \end{subfigure}
  \vspace{0.5em}
  \begin{subfigure}[b]{\textwidth}
    \centering
    \includegraphics[width=0.8\textwidth]{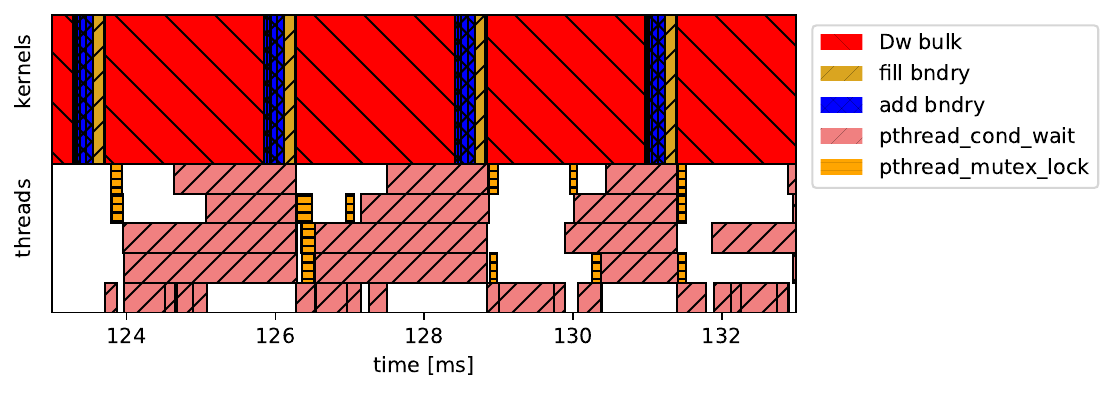}
    \caption{\code{THREAD\_NONBLOCKINGCOMMS}, four-dimensional process grid.}
  \end{subfigure}
  \caption{Nsight Systems timelines with 10\,ms of single-precision
  \(D_{\rm w}\) applications from the \code{time\_Dops} timing program. The
  panels show the CUDA kernels that perform the bulk operation, prepare the
  boundary data, and apply the received boundary contribution. In each case,
  the communication phase is covered by bulk execution in the displayed
  interval. In the threaded configuration, the MPI events identify API
  invocations on the helper thread rather than the asynchronous transfer
  duration. The two panels use different process grids and communication modes and are
  meant as illustrative examples, showing that the overlap of communication and computation
  is achieved in the same way in both cases.}
  \label{fig:dw-communication-timelines}
\end{figure}

Figure~\ref{fig:dw-communication-timelines} shows two successive \(D_{\rm w}\)
applications in \code{time\_Dops} for the nonthreaded 3D and threaded 4D
configurations. In both traces, the halo exchange starts before the bulk kernel
and remains masked until the boundary contribution is applied. This absence of
an exposed transfer delay is consistent with the weak-scaling results: the
lower rate of higher-dimensional grids reflects additional buffer preparation
and boundary work. For the threaded case, it must be highlighted that Nsight Systems records helper-thread
MPI API calls rather than the asynchronous-transfer duration, so the MPI trace may look different.
\begin{figure}[H]
  \centering
  \begin{subfigure}[b]{\textwidth}
    \centering
    \includegraphics[width=0.9\linewidth]{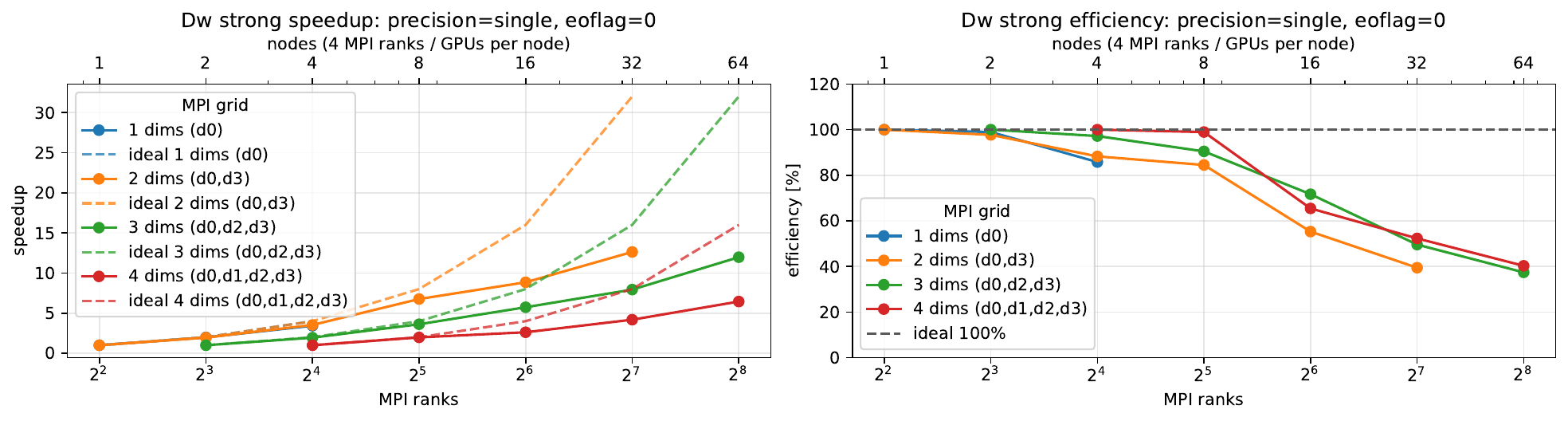}
    \caption{Leonardo: single precision.}
    \label{fig:strong-dw-leonardo-single}
  \end{subfigure}
  \par\medskip
  \begin{subfigure}[b]{\textwidth}
    \centering
    \includegraphics[width=0.9\linewidth]{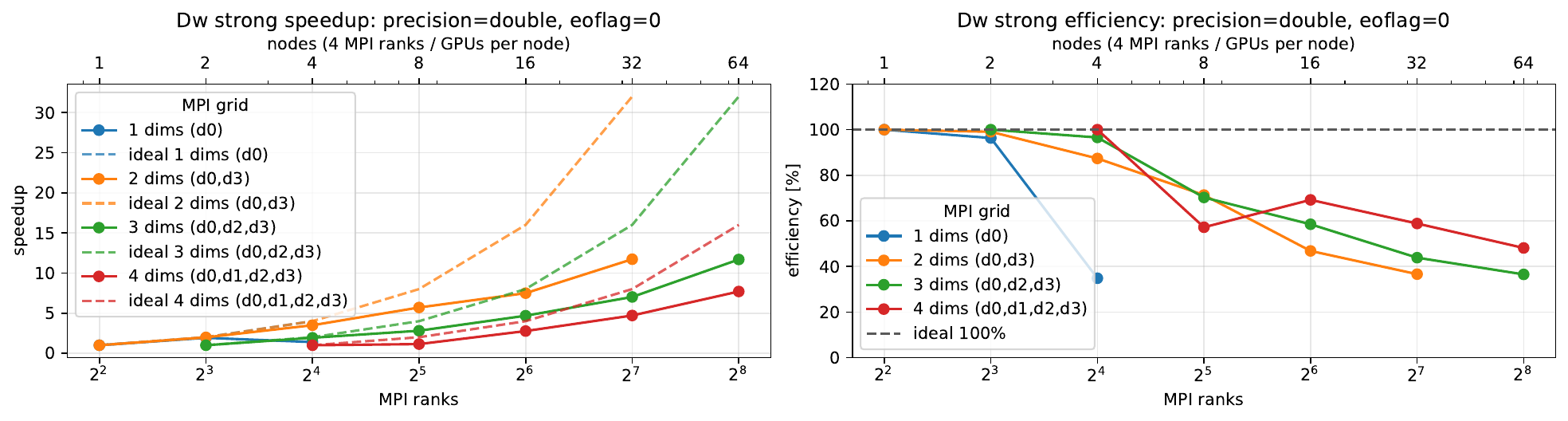}
    \caption{JUPITER: double precision.}
    \label{fig:strong-dw-jupiter-double}
  \end{subfigure}
  \caption{Strong scaling of the \(D_{\rm w}\) benchmark on Leonardo in single
  precision (top) and JUPITER in double precision (bottom). The left and
  right columns show strong speedup and efficiency, respectively. All panels
  use a fixed global lattice of \(128\times64^3\).
  Solid curves distinguish MPI grids with one to four decomposed directions.
  Dashed curves in the left column and the horizontal dashed line at 100\%
  in the right column indicate ideal strong scaling.}
  \label{fig:strong-dw-scaling}
\end{figure}

The complementary strong-scaling campaign fixes the global lattice to
\(128\times64^3\) and reduces the local lattice by increasing the MPI grid.
It uses the same one-, two-, three-, and four-dimensional decompositions as
the weak-scaling study.

Figure~\ref{fig:strong-dw-scaling} reports the current
\code{NONBLOCKINGCOMMS} measurements. Each process-grid family is normalised
to its smallest compatible allocation: 4 GPUs for one- and two-dimensional
grids, 8 GPUs for three-dimensional grids, and 16 GPUs for four-dimensional
grids. For sufficiently large local lattices, all configurations exhibit the
expected strong-scaling behaviour: increasing the allocation reduces the
\(D_{\rm w}\) application time. At more aggressive decompositions, the
efficiency falls as the bulk work per rank is reduced. At the same time, the relative cost
of packing, halo transfer, and boundary work increases. The onset and severity
of this loss depend on the process-grid topology, as in the weak-scaling
results.

\subsection{Deflated SAP--GCR: cost structure and scaling}
\label{sec:performance-dflsapgcr}

All measurements of the deflated solver reported in this section come from
the JUPITER Booster with the input parameters of
Table~\ref{tab:current-profile-input}. The times are the wall-clock duration
of the \code{dfl\_sap\_gcr\_gpu} solver call, as measured by the
\code{check\_dflsapgcr} program: the gauge configuration and the deflation
subspace are prepared before the measurement, while the per-call operator setup,
including the construction of the little Dirac operator, is part of the timed
call. The mode fields are renormalised at the end of the subspace generation,
and the little Dirac operator is therefore constructed from the final modes
in the solver call itself: this work is included in the times quoted.

The deflated solver is qualitatively different from \(D_{\rm w}\). A single
outer application combines the SAP smoother, conversion and residual work,
and a little-system solve. The little-system solve contains both local GPU
work and global reductions. Consequently, the communication cost is not
described by a single halo bandwidth, and the parts that dominate the runtime
are also the parts that required the most extensive porting and tuning.

\subsubsection{Cost structure and performance constraints}
\label{sec:current-profiling}

The performance of the port reflects the different demands of the solver
hierarchy: block-local SAP work, the coarse-system operator and projections,
and global reductions. The measurements show substantial use of the GPU
memory system and effective overlap of little-operator communication at the
profiled configuration. Together with the distribution of costs across the
solver hierarchy, these results support the conclusion that the port has
fulfilled its objective of mapping the existing solver effectively to GPU
hardware. Changes to the algorithmic approach therefore represent the
principal direction for substantial further performance gains.

Figure~\ref{fig:dfl-sap-gcr-breakdown} provides the organising view.
SAP and the little-system solve account for 42.9\% and 44.5\% of the
6.920\,s outer FGCR range, respectively. Improving either branch alone
therefore leaves a comparable contribution from the other.
Within the little-system branch, the inner preconditioner combines the
GCR preconditioner, \(\hat A_w\), and projections with global reductions.
The former group accounts for $1.928\,\mathrm{s}$; MPI reduce and broadcast calls
account for 0.587\,s, or 23.3\% of that inner preconditioner range.
The collective-call durations measure communication and synchronisation
cost as experienced by the profiled rank: they include data transfer,
waiting for participating ranks and local reduction and MPI processing.
Together with the inclusive timings, they
locate the major costs within the algorithm and show why a stencil-only
account is insufficient to explain solver performance.

\begin{figure}[p]
  \centering
  \resizebox{0.95\textwidth}{!}{\input{figures/dfl_sap_gcr_breakdown}}
  \caption{Hierarchical cost breakdown of the deflated SAP--GCR solver.
 Nodes give inclusive host NVTX time and fractions
  of their parent and the outer FGCR range. MPI boxes show elapsed time in blocking
  reduce/broadcast calls, including communication, rank-arrival waiting
  and local MPI processing. This timing
  tree and the kernel samples in Table~\ref{tab:current-kernel-counters}
  are separate captures.}
  \label{fig:dfl-sap-gcr-breakdown}
\end{figure}

\subsubsection{Kernel behaviour within the solver hierarchy}
\label{sec:current-kernel-characterization}

The SAP block-MR kernel and the single-precision \(\hat A_w\) bulk kernel
illustrate two different constraints within these major branches.
Table~\ref{tab:current-kernel-counters} combines execution time, off-chip
traffic rate, occupancy and scheduler issue activity. The occupancy
and memory-throughput columns describe different resources; the first describes
 how many groups of threads are resident on the GPU and thus available to cover one another’s waiting periods,  
the second the rate at which the data are transferred. 

\begin{table}[htbp]
\centering\small
\setlength{\tabcolsep}{10pt}
\begin{tabular}{lrrrrr}
\toprule
Kernel & Time & HBM & DRAM & Occupancy & Issue \\
 & [$\mu$s] & [TB/s] & [\%] & achieved/theory & [\%] \\
\midrule
$\hat A_w$ 32bit bulk & 81 & 2.58 & 64.2 & 47.8 / 50.0 & 21.5 \\
SAP block MR  & 6756 & 1.81 & 45.0 & 12.46 / 12.50 & 24.2 \\
\bottomrule
\end{tabular}
\caption{Nsight Compute characterisation of two important kernels.
Four launches are sampled per row. Bandwidth is summed DRAM read and
write bytes divided by summed duration. DRAM is the throughput indicator and issue is the
scheduler issue activity. The $\hat A_w$ and SAP samples are from separate captures. 
Measurement conditions are given in \ref{app:profiling}.}
\label{tab:current-kernel-counters}
\end{table}

The SAP block solver keeps intermediate results in fast register storage and sustains
1.81~TB/s of high bandwidth memory (HBM) traffic. With its current register requirements, two
thread blocks fit on each GPU processing unit (SM). The measured occupancy
nearly reaches the corresponding 12.5\% ceiling, showing that the kernel
keeps nearly the maximum number of threads resident under this
configuration. The counters suggest that further gains could come from
balancing this use of fast storage with more independent work, allowing
the GPU to continue computing while some threads wait for data.

The little-operator bulk kernel achieves 47.8\% occupancy, close to the
50\% allowed by its current launch configuration, and sustains
2.58~TB/s of HBM traffic. Its L2 throughput indicator reaches 89\%,
showing substantial activity in the on-chip cache between the processors
and HBM. Together, these measurements show that the kernel keeps most of
the available thread capacity occupied while moving data at a high rate.
The scheduler issue activity of 21.5\% measures how frequently new
instructions can be issued: resident threads may still be waiting for
data before their next instruction is ready. The accompanying waiting
counters tell the same story: the threads are waiting for data, and the
obvious remedy is to keep more independent calculations in flight during
these waits. This provides a
direction for building on the achieved memory throughput without assuming
that any single memory component determines the entire kernel time.

The two kernels therefore encounter different combinations of resource
and dependency constraints. Together with the cost distribution in
Fig.~\ref{fig:dfl-sap-gcr-breakdown}, these observations explain why
improving one hardware metric or one isolated kernel need not produce a
comparable improvement in the complete solver.

\begin{figure}[htbp]
  \centering
  \begin{subfigure}[b]{\textwidth}
    \centering
    \includegraphics[width=0.8\textwidth]{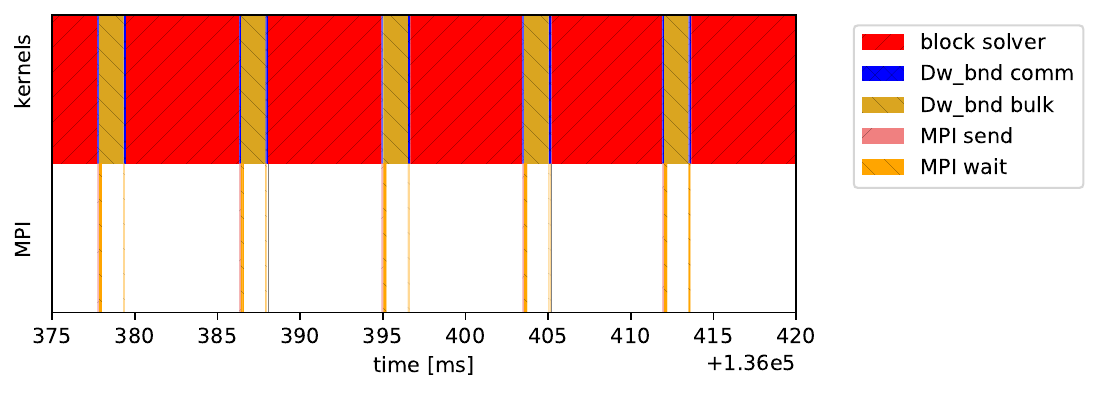}
    \caption{SAP: sustained execution of the block-solver kernels over 45~ms.}
  \end{subfigure}

  \bigskip
  
  \begin{subfigure}[b]{\textwidth}
    \centering
    \includegraphics[width=0.8\textwidth]{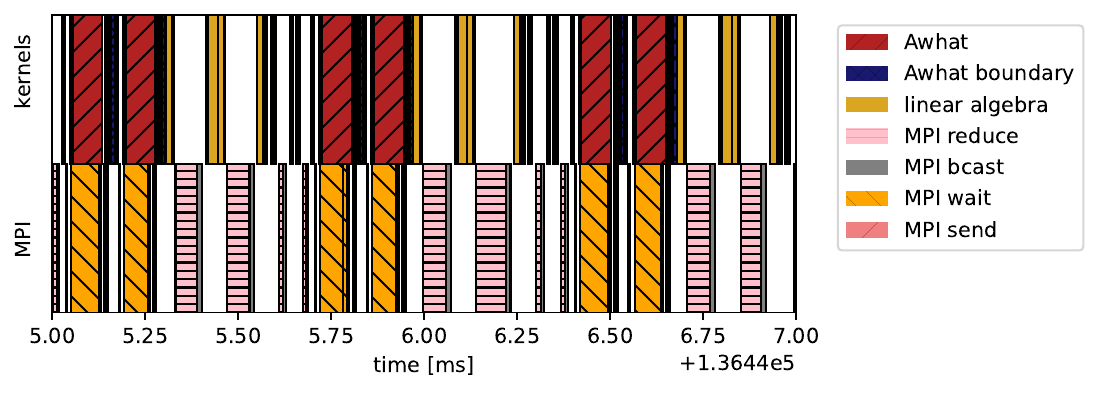}
    \caption{Little system: groups of GPU kernels interleaved with MPI activity over about 2~ms.}
  \end{subfigure}
  \caption{Timeline data collected with Nsight Systems for the two principal solver
  branches. The CUDA rows display device execution; the MPI rows place host
  communication calls alongside it. }
  \label{fig:dflsapgcr-kernel-timelines}
\end{figure}

Figure~\ref{fig:dflsapgcr-kernel-timelines} gives a visual counterpart to
this distinction. The SAP panel shows a sustained sequence of block-solver
kernels, whereas the little-system panel shows shorter groups of GPU work
interleaved with MPI activity. The snapshots illustrate how local computation
and communication are organised within the two branches of the solver.

\subsubsection{Communication within the overall cost}
\label{sec:current-awhat-overlap}

The $\hat A_w$ trace shows that communication completion is largely
overlapped with GPU work at the measured eight-rank configuration.
Of the completion-wait duration within single- and double-precision
$\hat A_w$ host ranges, 96.2\% and 98.3\%, respectively, overlaps recorded
GPU activity.
In the construction of the little Dirac operator, the bulk hopping terms for the
$N_s^2$ pairs of modes are computed by kernels that run concurrently on
several CUDA streams, while the boundary data of all modes are packed into
one message per face and exchanged non-blocking, so that this communication
is hidden behind the computation. This is a different strategy from the CPU
code, which exchanges the boundary data face by face and, in addition,
partially accumulated operator matrices.
These percentages concern completion waits, not all communication costs.
The global reductions needed in the Krylov solver are shown separately in the timing tree.
They introduce
global dependencies and are not characterised by this halo-overlap result.
This distinction is essential when relating the local kernel measurements
to the scaling of the complete solver.

\subsubsection{Weak-scaling proxy}
In this campaign, the local lattice is held at
\(96\times64\times32\times32\), while the process grid is
\(P_t\times1\times2\times2\). The gauge fields of the enlarged lattices
are obtained by unfolding the original configuration, which alters the distribution
of the modes within the fields. The results reported in this section are therefore
not a weak-scaling analysis in the strict sense, but rather a proxy for the
ability of the code to act on larger configurations.
The normalised timing reported by the check
program---microseconds per lattice point and GCR
iteration---is the appropriate local-work measure in this case. The raw
time-to-solution is reported as well, but the solver status changes with the
global temporal extent, and it therefore contains an algorithmic contribution
in addition to the parallel cost.

\begin{table}[tb]
\centering
\small
\begin{tabular}{rrrrr}
\toprule
GPUs & global temporal extent & normalised time [\(\mu\)s] &
weak efficiency [\%] & raw solver time [s] \\
\midrule
  8 &  192  & 0.0253 & 100.0 &  8.60 \\
 16 &  384  & 0.0270 &  93.7 &  9.17 \\
 32 &  768  & 0.0328 &  77.1 & 11.1 \\
 64 & 1536  & 0.0665 &  38.0 & 23.0 \\
128 & 3072  & 0.0745 &  34.0 & 25.8 \\
256 & 6144  & 0.1060 &  23.9 & 38.8 \\
\bottomrule
\end{tabular}
\caption{Weak-scaling proxy of the deflated SAP--GCR solver. The local lattice and
algorithmic input parameters are fixed. Efficiency is normalised to the
8-GPU point using the timing per lattice point and GCR iteration.
The raw solver time is displayed separately because the reported solver status
changes across the sequence.}
\label{tab:dflsapgcr-weak-scaling}
\end{table}
With a large local lattice of \(96\times64\times32\times32\), the solver
accommodates substantially larger global problems with modest increases in time to
solution at moderate GPU counts.
Doubling the global volume and allocation from 8 to 16 GPUs retains
93.7\% normalised efficiency, with the solve time increasing from
8.60 to 9.17\,s. Quadrupling the volume and allocation to 32 GPUs retains
77.1\% efficiency and gives a solve time of 11.1\,s.

Each measurement involves a full solution on the enlarged lattice. Each
doubling of a lattice extent fills the additional region of the field with
an appropriately transformed copy of the original configuration; in addition,
the number of deflation
vectors \(N_s\) is held fixed while the global volume grows, so that the
effectiveness of the deflation changes along the sequence, and the normalised
timing includes an algorithmic drift in addition to the parallel cost.

Within this scope, the favourable results at moderate allocations and the continued ability
to solve much larger systems provide a positive basis for further
algorithmic development at larger scales.

\subsubsection{Strong scaling}

The strong-scaling campaign fixes the global lattice to
\(192\times64^3\). The reported solver status is essentially unchanged
\((54,3,65)\)--\((54,3,66)\); the status triple reports the number of
outer GCR iterations followed by two averaged inner little-Dirac iteration
counters, so the algorithmic work is the same along the sequence and the raw
solver time provides a meaningful
strong-scaling measure. Table~\ref{tab:dflsapgcr-strong-scaling} uses the
8-GPU point as the reference.

\begin{table}[H]
\centering
\small
\begin{tabular}{rrrrr}
\toprule
GPUs & local lattice & solver time [s] & speedup & efficiency [\%] \\
\midrule
 8 & \(96\times64\times32\times32\) & 8.66 & 1.00 & 100.0 \\
16 & \(48\times64\times32\times32\) & 5.29 & 1.64 &  81.9 \\
32 & \(24\times64\times32\times32\) & 3.82 & 2.27 &  56.7 \\
64 & \(24\times64\times16\times32\) & 3.08 & 2.81 &  35.1 \\
\bottomrule
\end{tabular}
\caption{Strong scaling of the deflated SAP--GCR solver on a fixed
\(192\times64^3\) lattice. Speedup and efficiency are defined by
Eq.~\eqref{eq:strong-scaling-definitions} with \(P_0=8\).}
\label{tab:dflsapgcr-strong-scaling}
\end{table}

The strong-scaling results are favourable while each GPU
retains a sufficiently large local lattice. Doubling the allocation from
8 to 16 GPUs reduces the solve time from 8.66 to 5.29\,s, retaining
81.9\% parallel efficiency with a local lattice of
\(48\times64\times32\times32\). Further increases in the allocation
continue to reduce the time-to-solution, reaching 3.08\,s on 64 GPUs,
a speedup of 2.81 relative to the eight-GPU run, although the parallel
efficiency at that point has dropped to 35.1\%, with a local lattice of
\(24\times64\times16\times32\). These results illustrate
the benefit of retaining enough local work per GPU to exploit the port
effectively. As the local volume decreases, the efficiency must be
interpreted in the context of the combined costs of SAP, little-system
work and global synchronisation described above.

\begin{figure}[H]
  \centering
  \includegraphics[width=\textwidth]{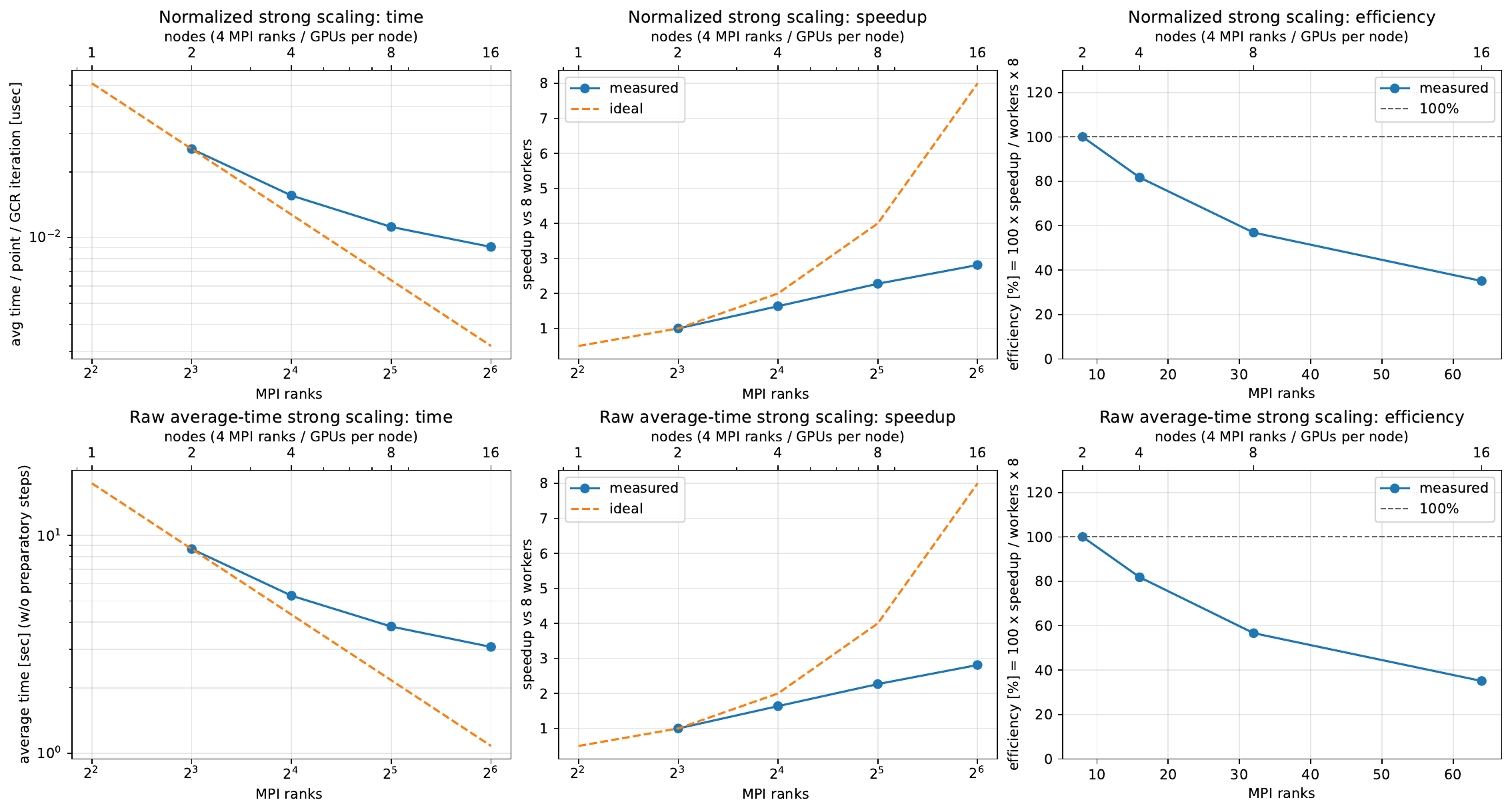}
  \caption{Strong-scaling results for the deflated SAP--GCR solver on the
  fixed \(192\times64^3\) lattice. The upper row reports normalised time per
  lattice point and GCR iteration; the lower row reports raw
  solver time. The centre and right panels show speed up and efficiency. Circles
  denote measurements, dashed curves ideal scaling, and red markers and dotted
  curves the fitted extrapolation.}
  \label{fig:dflsapgcr-strong-scaling}
\end{figure}

\subsubsection{Comparison to the CPU code}
On the two nodes of JUPITER with 4 GH200 GPUs each a single solution takes 8.5\,s or 6.6\,s without the initial setup 
in the first inversion. 
We can compare this to the CPU code on 8 AMD EPYC 128 core processors, with one CPU per node, where the latter time is 24.9\,s.
The power consumption of the GPU nodes is reported to be 2500\,W, or 635,W/GPU. As a rough estimate we can
give 500,W per CPU node. The reduced time-to-solution therefore shows a clear decrease in the energy used
to complete this task, but we acknowledge that this number is subject to significant variance due to different
hardware and software configurations.

  \section{Conclusions}

Porting a legacy CPU package to GPUs is not a trivial task and many
low-level routines had to be re-implemented. It was a priori
not obvious that the algorithms which had been developed for the CPU would
also work well on the new architecture.
The results support the successful completion of the porting objective:
an effective GPU realisation of the existing deflated SAP--GCR solver.
The principal kernels sustain substantial memory throughput and nearly
reach the occupancy permitted by their resource requirements, while the
profiled little-operator execution largely overlaps communication
completion with GPU work. These achievements provide a strong foundation
for the complete solver, whose cost is distributed across SAP, the
little-system solve and their associated global dependencies. In our tests, the comparison
of the energy consumption for the solution of a single system is in favor
of the GPUs; however, the performance varies between systems, so that it is difficult 
to make a definitive statement.

The GPU port described in this paper and the Gaussian-process parameter-tuning
tool of \ref{app:hyperparameter-optimization} are publicly developed
as open source~\cite{openQCDgpu,openqcd-tuner}.

The next stage is to build on this implementation through the porting of the remaining configuration generation routines.
 Compared to the current stage, the number 
of low-level routines is much smaller such that this is a relatively
minor, albeit important, step.

\section*{Acknowledgements}
We thank Martin L\"uscher for a thorough review of the manuscript and many
valuable comments. A.R.\ thanks Claudio Pica for stimulating discussions. S.S. thanks the members of FOR5269 for discussion.
We thank the Gauss Centre for Supercomputing e.V. (GCS) for providing computing
 time on the Supercomputers JUPITER and JUWELS \cite{JUWELS} at the Jülich Supercomputing Centre via the John von Neumann Institute for Computing.
  JUPITER is supported by the EuroHPC JU and GCS through funding by the European Commission, the German Federal Ministry of Research, Technology and Space, and the Ministry of Culture and Science of the State of North Rhine-Westphalia.
JUWELS is supported by GCS through funding by the German Federal Ministry of Research, Technology and Space and the Ministry of Culture and Science of the State of North Rhine-Westphalia.
We acknowledge EuroHPC Joint Undertaking for awarding us access to Leonardo at CINECA, Italy. We are also grateful for using the PAX cluster at DESY at Zeuthen.
S.S. was in part supported by the DFG funded research unit FOR5269.

\appendix
\section{Gaussian-process optimisation of solver parameters}
\label{app:hyperparameter-optimization}

Algorithmic choices such as block sizes, subspace dimensions and
inner-solver tolerances can be collected into a hyperparameter vector
\(\boldsymbol{\theta}\), containing discrete and continuous components.
Their optimisation is formulated as
\begin{equation}
  \boldsymbol{\theta}_{\star}
  \in \mathop{\mathrm{arg\,min}}_{\boldsymbol{\theta}\in\mathcal{A}}
  C(\boldsymbol{\theta}),
  \label{eq:tuner-problem}
\end{equation}
where \(C\) is a measured computational cost and \(\mathcal{A}\) is the
admissible parameter space at fixed physical problem, hardware allocation
and numerical accuracy. Evaluations require running the algorithm and
may exhibit timing fluctuations, motivating sequential optimisation
within a limited measurement budget.

Additionally, the hardware constraint \(M(\boldsymbol{\theta})\leq M_{\mathrm{avail}}\),
where \(M\) is the peak device-memory requirement, defines part of
\(\mathcal{A}\). An out-of-memory abort supplies feasibility information;
it does not measure the solve time or establish mathematical
nonconvergence. Such observations characterise the boundary of the
admissible domain.

\paragraph{Gaussian-process Bayesian optimisation}
A Gaussian process (GP) describes the unknown dependence of the cost
on the parameters through a mean function and correlated fluctuations
\cite{RasmussenWilliams:2006}. For any finite set of parameter choices,
the corresponding function values are assigned a multivariate Gaussian
distribution. Its mean \(m\) provides an initial estimate, while the
covariance \(k\) specifies how values at different parameter choices
are related. Writing \(f\) for the cost, or a chosen transformation of
it, this model is denoted by \(f\sim\mathcal{GP}(m,k)\).

Here \(f\) describes computational cost at fixed physics.\footnote{GP
applications in particle physics include reconstruction of QCD spectral
functions \cite{Horak:2021gp,DelDebbio:2024gp} and determination of parton
distribution functions from scattering and lattice data
\cite{Candido:2024gp}. These studies infer physical functions from data.
A closer use of GP-based Bayesian optimisation is the tuning of
\textsc{Pythia8} shower and hadronization parameters against LEP data
\cite{AlKadhim:2025bo}.}
Our measurements are timings obtained directly from benchmark runs.
The GP guides which numerical settings to test next, seeking a low-cost
solution under hardware and accuracy constraints. The physical problem
is prescribed, and its Dirac solution continues to be computed by
openQCD; the GP predicts the cost of that computation.

The measured values \(y_i\), collected in
\(\mathcal{D}_n=\{(\boldsymbol{\theta}_i,y_i)\}_{i=1}^{n}\), update this
description, allowing for measurement noise. At an untested point,
the updated model gives an estimate \(\mu_n(\boldsymbol{\theta})\)
and its uncertainty \(s_n(\boldsymbol{\theta})\). These guide the next
measurement towards either a predicted lower cost or a region where
the cost is still poorly known \cite{Jones:1998ego,Snoek:2012bo}.
One selection criterion is the \emph{expected improvement}: the
statistical average of the possible reduction below the best measured
feasible result, counting only positive improvements. For a Gaussian
prediction, with an adjustable improvement margin \(\xi\), it is
\begin{equation}
 \begin{split}
  \mathrm{EI}_n(\boldsymbol{\theta})
    &= \Delta_n\,\Phi\!\left(\frac{\Delta_n}{s_n}\right)
       +s_n\,\phi\!\left(\frac{\Delta_n}{s_n}\right),\\
  \Delta_n
    &= f_{\mathrm{best}}-\mu_n(\boldsymbol{\theta})-\xi ,
 \end{split}
 \label{eq:tuner-ei}
\end{equation}
where \(f_{\mathrm{best}}\) is the lowest measured feasible value.
The adjustable margin \(\xi\geq0\) sets a more demanding target
\(f_{\mathrm{best}}-\xi\). A possible outcome contributes only if its
cost lies below this target, and the contribution is the reduction
beyond the margin, \(f_{\mathrm{best}}-f-\xi\). With \(\xi=0\), any
reduction counts, and uncertainty still enters the selection through
\(s_n\). Increasing \(\xi\) suppresses small gains near the current best
point and can favour less explored points whose uncertainty leaves
room for a larger improvement. The margin has the same units as \(f\);
for the standardized logarithmic cost used here, it is dimensionless.
It controls the search preference, while the required solver accuracy
is specified independently.

Here \(\Phi\) and \(\phi\) are the cumulative
distribution and probability density of a Gaussian with zero mean
and unit variance, and \(s_n=s_n(\boldsymbol{\theta})\).
For vanishing uncertainty the expression reduces to
\(\max(\Delta_n,0)\). The next trial is chosen by maximising this score.

The memory constraint enters the choice of the next trial through a
second model \cite{Gelbart:2014constraints}. For each candidate, the
timing model predicts its expected improvement, while the memory model
estimates the probability that it fits in the available device memory.
Assuming the two models are independent after including the data, the
candidate is assigned the score
\begin{equation}
 \alpha_n(\boldsymbol{\theta})
 = \mathrm{EI}_n(\boldsymbol{\theta})\,
   P\!\left(M(\boldsymbol{\theta})\leq M_{\mathrm{avail}}
     \mid\mathcal{F}_n\right),
 \label{eq:tuner-constrained-score}
\end{equation}
where \(\mathcal{F}_n\) records the memory outcomes of previous trials.
The next point is the candidate with the largest \(\alpha_n\).
A probability close to one leaves its expected-improvement score
almost unchanged; a small probability reduces its priority, even if
the predicted gain is large. Points known to exceed the memory limit
are excluded before this ranking.

In this construction, valid completed runs provide timings to the cost
model, and memory failures update the memory model. The constraint
changes the selection score, while the cost model remains fitted to
measured timings. Assigning an artificial large timing to an
out-of-memory abort would instead introduce a fictitious observation.
Because the GP relates costs at nearby parameter choices, this can
also bias its predictions for feasible neighbours and create an
artificial rise in the estimated cost near the memory boundary.

\paragraph{Implementation for openQCD}
The Python tool \code{openqcd-gp-tuner}~\cite{openqcd-tuner} tunes SAP and deflation block
sizes, subspace-generation parameters, Krylov dimensions and inner
tolerances for the deflated SAP--GCR solver at fixed geometry.
Logs supply timings, status flags and residual checks to an observation
database. A GP models standardized log-objectives using a
Mat\'ern-\(5/2\) kernel with separate coordinate length scales and fitted
noise. Following initial exploration, proposals maximise expected
improvement over a sampled pool with soft block-volume penalties.
The current prototype combines geometry and memory constraints with
an empirical out-of-memory guard, but also assigns penalty objectives
to failed runs. In the terms of the construction above, such penalty
objectives are fictitious observations: they can bias the predicted cost
upward in the neighbourhood of failed runs and create an artificial rise
of the estimated cost near the memory boundary. The separable
feasibility treatment of Eq.~\eqref{eq:tuner-constrained-score}, with its
probabilistic memory model, is therefore a design target rather than a
description of the current prototype.

The selected parameters are rendered into the input file and the
candidate-dependent macros in \code{global.h}. A sequential Slurm
workflow can recompile, execute and acquire each new measurement, while
refreshing the dashboard. The current objective is
the timed solver call; preparation costs require separate accounting when relevant.
Final parameter choices require independent residual and reproducibility
checks.

An interactive, self-contained HTML dashboard summarises the campaign
through measured solve times, best-so-far progression, parameter histories
and a run table with status and residual checks. It compares runtime
with estimated GPU memory, marks observed memory failures, and highlights
low-memory successful runs within \(5\%\) of the best recorded solve time.
When sufficient observations are available, model diagnostics show GP
predictions with uncertainty intervals, comparisons with the training
measurements, expected improvement, and predicted effects of local
parameter changes near the best observed point. These views distinguish
measured results from model estimates.
The dashboard was written with assistance from ChatGPT.

\section{Profiling setup and measurement scope}
\label{app:profiling}

We characterize the JUPITER implementation at commit
\texttt{660c26b}.
The measurement uses \code{check\_dflsapgcr} on one gauge configuration,
\code{J250r001n100}, with eight MPI ranks on two nodes and one GPU per rank.
The global lattice is \(192\times64^3\), the local lattice is
\(96\times64\times32\times32\), and the process grid and process block are
\(2\times1\times2\times2\) and \(1\times1\times2\times2\), respectively.

The device is an \texttt{NVIDIA GH200 120GB} (the SKU designation; the GPU
provides 96~GB of HBM3, 97280~MB of global memory) with 132 streaming
multiprocessors and compute capability 9.0.
The environment uses NVIDIA compilers 25.9 with CUDA 13,
ParaStationMPI 5.13.0-1-mt, Nsight Systems 2025.5.1 and Nsight Compute
2025.3.1. 
CUDA-aware MPI, \code{NONBLOCKINGCOMMS}, \code{DOUBLE\_AW} and
uncompressed gauge links are reported by the application.
The \code{DOUBLE\_AW} compile-time flag selects the double-precision construction and
application of the little Dirac operator $A_w$: its block matrices and boundary terms are
computed from double-precision Dirac applications and spinor products, with the
single-precision deflation-subspace fields promoted on load.

The extra compilation flags also include
\code{AFFINITYREPORT}, \code{WITHHWLOC}, \code{USE\_AW\_STREAMS},
\code{SCOPED\_GPU\_MPI\_SYNC}, \code{INNER\_DEV\_SCALARS}.

\begin{table}[htbp]
\centering\small
\begin{tabular}{p{0.27\linewidth}p{0.65\linewidth}}
\toprule
Input & Value \\
\midrule
Physical parameters & $\kappa=0.1372067$, $c_{\rm sw}=1.8248654$, $\mu=0$;
\code{isw=0}, \code{eoflg=0} \\
Boundary input & \code{type=3} \\
SAP & Block $4^4$; \code{isolv=0}, \code{nmr=6}, \code{ncy=3} \\
Deflation subspace & Block $4^3\times8$; $N_s=24$ \\
Subspace generation & $\kappa=0.1372067$, $\mu=0$;
\code{ninv=11}, \code{nmr=10}, \code{ncy=5} \\
Deflation projection & \code{nkv=28}, \code{nmx=32}, \code{res=0.02},
\code{nmx\_gcr=32}, \code{res\_gcr=0.15} \\
Outer GCR & \code{nkv=8}, \code{nmx=500}, \code{istop=0},
\code{res=1e-12} \\
\bottomrule
\end{tabular}
\caption{Input for the current eight-rank profiling configuration
(\code{RES\_21947}). These parameters are not assigned to the separate
SAP counter capture in Table~\ref{tab:current-kernel-counters}.}
\label{tab:current-profile-input}
\end{table}

The solver parameters in Table~\ref{tab:current-profile-input} are organized
by algorithmic level. The outer flexible GCR is controlled by \code{nkv} (the restart
length), \code{nmx} (the maximal total number of Krylov vectors), \code{res} (the
requested residual tolerance) and \code{istop}, the choice of the residual norm:
\code{istop=0} selects the global $L_2$-norm criterion and \code{istop$\neq$0} the
uniform (maximum componentwise) norm. In all runs reported here \code{istop=0} is
used, with the residual normalized to the norm of the source. The
deflation-projection solve inside the preconditioner follows the same
conventions, with the parameters \code{nkv}, \code{nmx} and \code{res} of its
own, and its inner preconditioning GCR the parameters \code{nmx\_gcr} and
\code{res\_gcr}. The SAP sweeps are controlled by \code{ncy} (cycles), \code{nmr}
(minimal-residual iterations per block solve) and \code{isolv} (block-solver
variant). On return, the solver status reports the number of outer GCR iterations
and two averaged inner little-Dirac iteration counters.

The unprofiled enclosing \code{dfl\_sap\_gcr\_gpu} call takes
8.4\,s. Separate Nsight Systems and Nsight Compute executions report
18.8\,s and 39.1\,s for that call, respectively.
These timings include operator preparation outside the inner
\code{fgcr\_gpu} range and can also be affected by capture activation
and deactivation. These GPU durations and the enclosing host times have different scopes.

The NCU measurements use 33 replay passes per sampled launch; clocks
are unmodified and device-memory backup into host memory is reported.
Replay and save/restore affect execution and cache history, so NCU job
timing is not a benchmark. The unprofiled point, Nsys host ranges,
GPU kernel durations, projection spans and NCU samples remain distinct
measurements. 
The scaling results in the main text are separate measurements and are
not inferred from this rank-zero profile.

\bibliography{bibliography}
\bibliographystyle{elsarticle-num}

\end{document}